\documentclass[aps,prc,
 twocolumn,
	superscriptaddress,
	showpacs,preprintnumbers,amsmath,amssymb,nofootinbib,
	longbibliography
	]{revtex4-2}
\PassOptionsToPackage{dvipsnames}{xcolor}

\usepackage[
	colorlinks=true,
	pdfstartview=FitV,
	linkcolor=blue,
	citecolor=magenta,
	urlcolor=blue,
	bookmarks=true,
	bookmarksnumbered=true,
	pdftitle={},
	pdfauthor={}
]{hyperref}

\usepackage{bbm,bm,mathtools,color,slashed}
\usepackage{amssymb,amsmath}
\usepackage[T1]{fontenc}

\usepackage[all]{xy}

\usepackage{graphicx}

\usepackage[framemethod=tikz]{mdframed}
\usepackage{tikz}
\usepackage{tikz-feynhand}

\tikzset{
  densityvertex/.style={
    circle,
    draw=black,
    fill=white,
    minimum size=5pt,
    inner sep=0pt,
    line width=0.6pt
  },
  seagullvertex/.style={
    circle,
    draw=black,
    fill=gray,
    minimum size=14pt,
    inner sep=0pt,
    line width=0.6pt
  },
  kappavertex/.style={
    rectangle,
    draw=black,
    fill=black,
    text=white,
    minimum size=0.6cm,
    inner sep=0pt,
    font=\bfseries\boldmath\fontsize{13}{13}\selectfont
  }
}

\usepackage[normalem]{ulem}  % \sout{old text} for strikeout

\usepackage[most]{tcolorbox}

\newcommand{\cout}[1]{ \if 0 {#1} \fi }

\newcommand{\tr}{\mathop{\mathrm{tr}}}

\newcommand{\im}{\mathop{\mathrm{Im}}}

\newcommand{\rmi}{\mathrm{i}} 
\newcommand{\rme}{\mathrm{e}}

\newcommand{\para}{\parallel}

\newcommand{\tilV}{\widetilde{V}}

\newcommand\Gcal{\mathcal{G}}
\newcommand\Lcal{\mathcal{L}}

\newcommand\Ocal{\mathcal{O}}
\newcommand\Dcal{\mathcal{D}}

\newcommand\Rbb{\mathbb{R}}

\newcommand\SU{{\rm SU}}

\newcommand{\bk}{\bm{k}}

\newcommand{\bq}{\bm{q}}
\newcommand{\br}{\bm{r}}

\newcommand{\bnab}{\bm{\nabla}}

\newcommand{\bsigma}{\bm{\sigma}}

\newcommand{\bomega}{\bm{\omega}}

\newcommand{\U}{\text{U}}

\newcommand{\with}{\quad\mathrm{with}\quad}

\newcommand{\eff}{\mathrm{eff}}

\newcommand{\fm}{\mathrm{fm}}

\newcommand{\dd}{\mathrm{d}}
\renewcommand{\bell}{\bm{\ell}}
\newcommand{\rhat}{\hat{\bm r}}

\newcommand{\Vnn}{V_{nn}}
\newcommand{\Dpb}{D^{\rm pb}}
\newcommand{\Dcb}{D^{\rm cb}}
\newcommand{\Npb}{N^{\rm pb}}
\newcommand{\Ncb}{N^{\rm cb}}

\begin{document}
\preprint{KEK-TH-2897}

\title{
Nucleons in a pion superfluid at finite isospin chemical potential
}

\author{Asanosuke Jinno}
\email{ajinno@post.kek.jp}
\affiliation{Theory Center, IPNS, High Energy Accelerator Research Organization (KEK), 1-1 Oho, Tsukuba, Ibaraki 305-0801, Japan}

\author{Masaru Hongo}
\email{hongo@phys.sc.niigata-u.ac.jp}
\affiliation{Department of Physics, Niigata University, Niigata 950-2181, Japan}
\affiliation{RIKEN Center for Interdisciplinary Theoretical and Mathematical Sciences (iTHEMS), RIKEN, Wako 351-0198, Japan}

\date{\today}

\begin{abstract}
We investigate the spectrum and long-range two-body interactions of nucleons in a pion superfluid at finite isospin chemical potential $\mu_I$ starting from the leading-order chiral Lagrangian.
Considering the charged-pion-condensed ground state at $\mu_I<-m_\pi$, which spontaneously breaks the $\U(1)_I$ isospin symmetry, we derive the low-energy effective Lagrangian for the resulting gapless superfluid phonon and its coupling to nucleons by integrating out the massive mesonic modes.
For $\mu_I<-m_\pi$, the neutron becomes the lightest nucleon, while the proton can decay into a neutron by emitting a superfluid phonon.
We focus on the region where $-\mu_I$ is sufficiently large that the proton--neutron mass difference is much smaller than the masses of the massive modes.
In this regime, the low-energy physics can be described simply in terms of phonons and nucleons.
The proton decay width is much smaller than the static energy splitting between the proton and the neutron, allowing the proton to be treated as an unstable but long-lived particle.
We further show that the long-range neutron--neutron interaction is induced by two-phonon exchange and takes the asymptotic form of an attractive central potential with a van der Waals-type tail proportional to $-1/r^7$.
When the proton is retained as an explicit degree of freedom at intermediate distances, the potential also acquires spin-dependent components, including a tensor force.
\end{abstract}

\maketitle

\section{Introduction}

Nucleons play a central role in our understanding of the strong interaction.
The study of nucleon--nucleon interactions dates back to Yukawa's proposal of a meson-mediated nuclear force~\cite{Yukawa:1935xg}, followed by the development of phenomenological meson-exchange models~\cite{Nagels:1975fb,Machleidt:1987hj}.
Nuclear forces, in turn, provide essential input for nuclear many-body physics~\cite{Day:1967zza}.
Modern studies of nucleon properties and interactions are grounded in quantum chromodynamics (QCD) and driven by complementary advances in lattice QCD and chiral effective field theory (chiral EFT)~\cite{Epelbaum:2008ga}.
In particular, systematic low-energy descriptions of pion--nucleon dynamics and nucleon--nucleon interactions have been developed within chiral EFT~\cite{Weinberg:1990rz,Weinberg:1991um,Kaplan:1998tg,Kaplan:1998we,Entem:2003ft,Epelbaum:2004fk} (see also Refs.~\cite{Bernard:1995dp,Machleidt:2011zz} for reviews).
In parallel, lattice QCD now provides first-principles access to hadron spectra~\cite{BMW:2008jgk,Edwards:2011jj,Edwards:2012fx} and nucleon--nucleon interactions~\cite{Beane:2006mx,Beane:2006gf,Ishii:2006ec,Aoki:2023qih}.

Building on substantial progress in understanding nucleons
in the QCD vacuum, extending studies of their spectra and interactions to extreme environments is of great interest.
In hot QCD matter created in relativistic heavy-ion collisions, the restoration of approximate chiral symmetry leads to substantial changes in the constituent-quark masses and consequently in the hadron
spectrum, as predicted by chiral models~\cite{Klevansky:1992qe,Hatsuda:1994pi,Ratti:2005jh}.
At the high baryon densities expected in neutron-star interiors, baryon interactions provide essential input for determining the composition and equation of state of neutron-star matter~\cite{Akmal:1998cf,Baldo:1999rq,Vidana:2000ew,Nishizaki:2002ih}.
In addition, beta equilibrium and charge neutrality make neutron-star matter strongly neutron rich, so that its thermodynamic description involves both baryon and isospin chemical potentials.

While QCD at finite baryon chemical potential remains one of the most challenging regimes to study, considerable progress has been made in understanding QCD at finite isospin chemical potential $\mu_I$ with zero baryon chemical potential.
On the lattice side, in contrast to simulations at finite baryon chemical potential, those at finite $\mu_I$ are free from the fermion sign problem~\cite{Alford:1998sd}, giving direct first-principles access to the phase structure.
On the effective-theory side, for $|\mu_I|$ small compared with the QCD scale, chiral EFT provides a complementary low-energy description~\cite{Son:2000xc,Son:2000by,Kogut:2001id,Adhikari:2020kdn,Adhikari:2019mdk,Carignano:2016lxe,Andersen:2023ivj}.
Chiral EFT predicts the onset of charged-pion condensation at $|\mu_I|=m_\pi$ and a pion-superfluid phase%
\footnote{When the electromagnetic field is dynamical, this phase is more properly regarded as a superconducting phase because the pion condensate carries electric charge. 
Throughout this paper, we neglect electromagnetic interactions and refer to this phase as a pion superfluid.} for $|\mu_I|>m_\pi$.
The predicted onset and the resulting phase structure have been confirmed by lattice simulations~\cite{Kogut:2002zg,Brandt:2017oyy,Brandt:2022hwy,Abbott:2023coj,Abbott:2024vhj}.
Moreover, the chiral EFT framework has been applied to nucleons
at tree level, yielding their mass shifts in the pion-superfluid phase~\cite{Son:2000xc,Birse:2001sn}.

At finite $\mu_I$, the $\SU(2)_V$ symmetry of QCD is explicitly broken down to its Abelian subgroup generated by the third component of isospin, denoted by $\U(1)_I$.
Charged-pion condensation then spontaneously breaks the residual $\U(1)_I$ symmetry, giving rise to a gapless Nambu--Goldstone mode~\cite{Nambu:1961tp,Goldstone:1961eq,Goldstone:1962es}, identified as the superfluid phonon~\cite{Carignano:2016lxe,Andersen:2023ivj}.
Consequently, the low-energy dynamics of nucleons
in the pion superfluid is governed by their interactions with the superfluid phonon.
In particular, for $\mu_I<-m_\pi$, the tree-level mass formula~\cite{Son:2000xc,Birse:2001sn} identifies the neutron as the lightest nucleon, implying that proton decay into a neutron through phonon emission is kinematically allowed.
The same couplings can also mediate long-range neutron--neutron
interactions distinct from those in the vacuum.
These dynamical consequences of the phonon--nucleon
couplings, however, remain largely unexplored.

In this paper, we investigate the nucleon
spectrum and long-range two-body interactions in a pion superfluid.
Our analysis is based on an effective Lagrangian for the superfluid phonon and nucleons derived from the leading-order chiral Lagrangian.
By considering fluctuations around the charged-pion condensate and integrating out the amplitude mode, we obtain the low-energy effective Lagrangian for the phase mode, namely, the superfluid phonon.
The mixing between the amplitude and phase modes is encoded in the sound speed $c_s\neq 1$~\cite{Carignano:2016lxe,Andersen:2023ivj}.
We further obtain the phonon--nucleon Lagrangian by substituting the pion-condensed configuration into the usual $\SU(2)$ meson--nucleon
chiral Lagrangian at leading order.
This construction reproduces the known tree-level energy shifts of nucleons in the pion superfluid.

We then analyze the couplings of the neutron and proton to the superfluid phonon.
In the single-nucleon
sector, we show that the proton decays into a neutron by emitting a superfluid phonon and derive an analytic expression for its decay width.
Thus, at sufficiently low energies, the EFT contains only the neutron as a stable nucleon.
By comparing the decay width with the static proton--neutron energy splitting, we identify the region of $\mu_I$ in which the proton is sufficiently long-lived to be retained as an explicit degree of freedom.

\begin{figure}[t]
 \begin{center}
  \includegraphics[width=8cm]{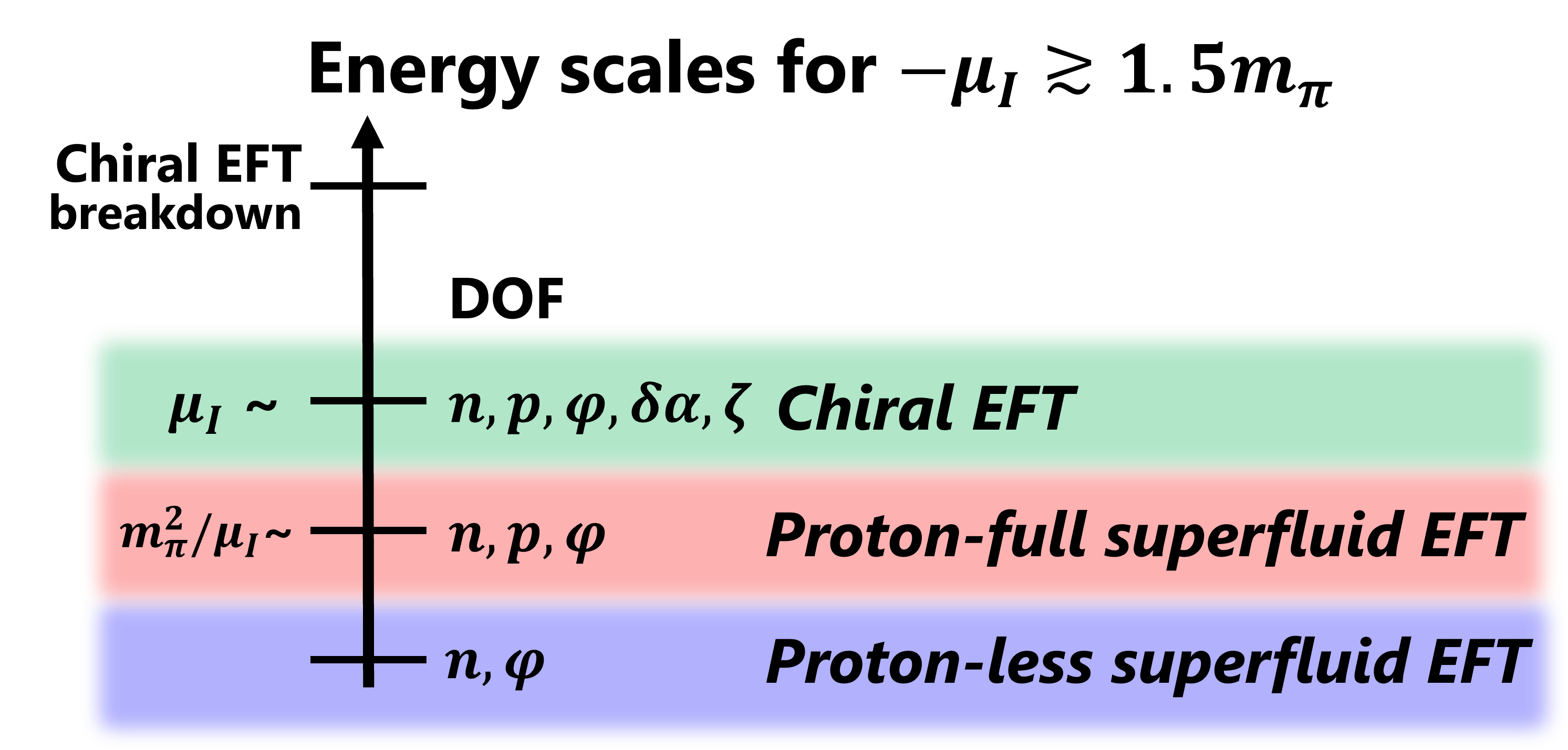}
 \end{center}
 \caption{
    Hierarchy of the effective field theories in the pion-condensed phase for the isospin chemical potential range $-\mu_I \gtrsim 1.5 m_\pi$.
    The gapless phonon mode corresponds to $\varphi$,
    while $\delta \alpha$ and $\zeta$ represent massive pionic modes.
 }
\label{fig:EFThierarchy}
\end{figure}

Figure~\ref{fig:EFThierarchy} summarizes the resulting hierarchy of EFTs considered in this work.
Below the chiral EFT breakdown scale, the theory contains the gapless phonon and massive mesonic modes, as well as nucleons.
At lower energies, the massive mesonic modes are integrated out, with their effects encoded in low-energy parameters such as the sound speed $c_s$.
At intermediate scales, the unstable proton is retained explicitly in the resulting phonon--nucleon EFT, whereas in the deep infrared only the gapless phonon and the stable neutron remain.
In the nucleon sector, we refer to the EFTs in these two regimes as the \textit{proton-full} and \textit{proton-less} EFTs, respectively.

Based on this scale hierarchy, we evaluate the long-range contributions to neutron--neutron
interactions induced by phonon exchange.
At asymptotically long distances, the proton can be integrated out, and the leading long-range neutron--neutron interaction arises from two-phonon exchange, yielding an attractive central potential with a van der Waals-type (or Casimir--Polder-type) tail proportional to $-1/r^7$~\cite{CasimirPolder1948,Brambilla:2015rqa,Brambilla:2017ffe,Fujii:2022bua}.
At intermediate distances, retaining the proton as an explicit degree of freedom generates spin-dependent contributions, including a tensor force, through the intermediate-proton channel.
By comparing the proton-full and proton-less descriptions, we show that both yield the same asymptotic van der Waals-type tail, and we clarify the distance range over which the proton can be integrated out.
Since finite-isospin QCD is accessible to lattice simulations, these results provide a useful analytic baseline for future studies of baryonic correlation functions in the pion-superfluid phase.

The paper is organized as follows.
In Sec.~\ref{sec:primer}, we review the pion-condensed phase at finite isospin chemical potential and the low-energy effective Lagrangian for the superfluid phonon.
In Sec.~\ref{sec:nucleon-in-superfluid}, we construct the leading-order phonon--nucleon Lagrangian by substituting the pion-condensed configuration and investigate single-nucleon properties, including the mass shifts and proton decay width.
In Sec.~\ref{sec:nn-interaction}, we study the long-range neutron--neutron potential in both the proton-less and proton-full EFTs.
Section~\ref{sec:summary} is devoted to a summary and outlook.
Appendices~\ref{app:Four-derivative} and~\ref{app:pot-two-phonon-exch}
present the details of the calculations
for the two-phonon exchange potentials.
Throughout this paper, we use natural units with $\hbar = c = 1$.

\section{Primer to pion condensation and superfluid EFT}
\label{sec:primer}

In this section, we review the description of pions at finite isospin chemical potential $\mu_I$ within chiral EFT~\cite{Son:2000by,Kogut:2001id,Carignano:2016lxe,Andersen:2023ivj} and derive the resulting superfluid EFT from the leading-order chiral Lagrangian.
Starting from the chiral Lagrangian at finite $\mu_I$, we determine the pion-condensed ground-state configuration and derive the effective Lagrangian for the superfluid phonon by integrating out the massive modes.

The leading-order chiral Lagrangian for the pions in the presence of $\SU(2)_R \times \SU(2)_L$ background fields is given by~\cite{Gasser:1983yg,Gasser:1984gg,Leutwyler:1993iq}
\begin{equation}
  \Lcal_{\pi}
  = \frac{f^2}{4}
  \left[
   \eta^{\mu\nu} \tr (D_\mu U D_\nu U^\dag)
   +  \tr (\chi^\dag U + U^\dag \chi) 
  \right],
  \label{eq:chiral-Lag}
\end{equation}
where $f$ denotes the pion decay constant.
The $\SU(2)$-valued field $U$ transforms as $U \to g_R U g_L^\dag$ under $(g_R,g_L) \in \SU(2)_R \times \SU(2)_L$ and is parameterized in terms of the pion field as
\begin{equation}
 U := \rme^{\rmi \pi/f},
\end{equation}
where we introduced
\begin{equation}
 \pi = 
 \pi^a \tau_a
 = 
 \begin{pmatrix}
  \pi^3 & \pi^1 - \rmi \pi^2 \\
  \pi^1 + \rmi \pi^2 & - \pi^3
 \end{pmatrix}
 =:
 \begin{pmatrix}
  \pi^0 & \sqrt{2} \pi^+ \\
  \sqrt{2} \pi^- & - \pi^0
 \end{pmatrix},
\end{equation}
with the isospin Pauli matrices $\tau_a~(a=1,2,3)$.
The spurion $\chi$, which encodes the quark mass matrix, is taken to be
$\chi = m_\pi^2\,\bm{1}_{2\times 2}$.
We define the covariant derivative as
\begin{equation}
\label{eq:covdev}
 D_\mu U
 := \partial_\mu U - \rmi R_\mu U + \rmi U L_\mu,
\end{equation}
where $R_\mu = R_\mu^a \frac{\tau_a}{2}$ and $L_\mu = L_\mu^a \frac{\tau_a}{2}$ are the background gauge fields associated with
$\SU(2)_R$ and $\SU(2)_L$, respectively.
Under local $\SU(2)_R \times \SU(2)_L$ chiral transformations, they transform as
\begin{subequations}
\begin{align}
  R_\mu 
  &\to g_R R_\mu g_R^\dag + \rmi g_R \partial_\mu g_R^\dag,
  \\
  L_\mu 
  &\to g_L L_\mu g_L^\dag + \rmi g_L \partial_\mu g_L^\dag.
\end{align}
\end{subequations}

The isospin chemical potential $\mu_I$ is introduced through the temporal component of the $\SU(2)_V$ background field in the third isospin direction.
Defining the vector combination
$V_\mu := (R_\mu+L_\mu)/2$, we set
\begin{equation}
 R_\mu^a = L_\mu^a = V_\mu^I \delta^a_3 
 \with
 V_\mu^I = \mu_I \delta_\mu^0.
 \label{eq:background-gauge}
\end{equation}
This background explicitly breaks the $\SU(2)_V$ symmetry down to its Abelian subgroup $\U(1)_I$, generated by the third component of isospin $I_3$.

To determine the ground-state configuration at finite $\mu_I$, we parameterize the chiral field as 
\begin{equation}
 U = A \bm{1}_{2\times 2} + \rmi B^a \tau_a,
 \qquad
 A,B^a \in \Rbb,
\end{equation}
with the constraint $A^2+B^a B^a=1$ as required by the unitarity condition $U U^\dag = \bm{1}_{2\times 2}$.
We choose the hyperspherical parametrization $(\alpha,\zeta,\varphi)$ as
\begin{equation}
 \begin{cases}
  A &= \cos \alpha, \\
  B^1 &= \sin\alpha \cos\zeta \cos\varphi, \\
  B^2 &= \sin\alpha \cos\zeta \sin\varphi, \\ 
  B^3 &= \sin\alpha \sin\zeta.
 \end{cases}
 \label{eq:vev-AB}
\end{equation}
It is worth noting that the residual $\U(1)_I$ symmetry acts on the $(B^1,B^2)$ plane as a rotation, $B^1+\rmi B^2 \to \rme^{\rmi\theta}(B^1+\rmi B^2)$, yielding a simple transformation rule
\begin{equation}
 \U(1)_I:~
 \varphi\to\varphi+\theta,
\end{equation}
while $\alpha$ and $\zeta$ remain invariant.
Substituting this parametrization into Eq.~\eqref{eq:chiral-Lag} gives
\begin{align}
  \Lcal_{\pi}(\alpha,\zeta,\varphi)
  &=
  \frac{f^2}{2}(\partial_{\mu}\alpha)^2
  +\frac{f^2}{2}\sin^2\alpha\,(\partial_{\mu}\zeta)^2
  \notag \\
  &\quad +\frac{f^2}{2}\sin^2\alpha\cos^2\zeta
    \left[(\partial_0\varphi+\mu_I)^2-(\bnab\varphi)^2\right]
  \notag \\
  &\quad +f^2 m_\pi^2 \cos\alpha.
  \label{eq:Lpi_spherical}
\end{align}

We now determine the ground-state configuration by minimizing the tree-level effective potential.
Assuming a static and spatially homogeneous configuration, we obtain the effective potential $V_{\eff}=-\Lcal_\pi$ as
\begin{align}
 V_{\eff}
 &=
  - \frac{f^2 \mu_I^2}{2}\sin^2\alpha\cos^2\zeta\, 
  - f^2 m_\pi^2 \cos\alpha.
  \label{eq:Veff_su2}
\end{align}
For $\sin \alpha \neq 0 $, the first term is minimized at $\cos^2\zeta=1$, so we set $\zeta=0$.
Completing the square in $\cos\alpha$ at $\zeta=0$ gives
\begin{align}
    V_{\eff}\big|_{\zeta=0}
    &=
    \frac{f^2 \mu_I^2}{2}
    \left(\cos\alpha - \frac{m_\pi^2}{\mu_I^2}\right)^2
    - \frac{f^2 m_\pi^4}{2\mu_I^2}
    - \frac{f^2 \mu_I^2}{2},
\end{align}
which leads to the ground-state condition
\begin{align}
    \alpha=\overline{\alpha}, \with
    \cos\overline{\alpha} =
    \begin{cases}
        1 & \text{ for } |\mu_I| \le m_\pi, \\
        \dfrac{m^2_\pi}{\mu_I^2} & \text{ for } 
        |\mu_I| > m_\pi. \\
    \end{cases}
    \label{eq:vacuum-gs}
\end{align}
This result indicates the onset of charged-pion condensation at $|\mu_I|=m_\pi$.
For $|\mu_I|>m_\pi$, the condensate has a nonzero amplitude $\overline{\alpha}\neq0$ with an arbitrary phase $\varphi$, signaling the spontaneous breaking of $\U(1)_I$.
Fluctuations of $\varphi$ describe the associated Nambu--Goldstone mode, namely, the superfluid phonon.

We note that the superfluid vacuum is not invariant under the parity transformation
\begin{align}
P:\quad
U(\overline{\alpha},\varphi)
\to
U(\overline{\alpha},\varphi+\pi).
\label{eq:parity}
\end{align}
Indeed, applying a further $\pi$ rotation of $\U(1)_I$ to
the parity-transformed vacuum induces
an additional shift of $\varphi$ by an angle of $\pi$,
resulting in the trivial shift $\varphi\to\varphi+2\pi$.
Thus, the vacuum remains invariant under the modified parity transformation~\cite{Brauner:2016lkh,Kojo:2024sca}
\begin{align}
\widetilde{P} = \rme^{\rmi\pi\tau_3/2}P.
\label{eq:parity-modified}
\end{align}
Since $\widetilde{P}$ is simply a combination of parity and an isospin rotation,
it is also a symmetry of the normal phase.
The effective Lagrangian in the superfluid phase must therefore respect this $\widetilde{P}$ symmetry.

We next derive the low-energy phonon Lagrangian by expanding around the pion-condensed ground state, $\alpha=\overline{\alpha}+\delta\alpha$.
The Lagrangian is expanded as
\begin{align}
    \Lcal_{\eff} = \Lcal_{\eff}^{(2)} + \Lcal_{\eff}^{(3)} + \cdots,
    \label{eq:Leff-all}
\end{align}
where the quadratic terms in the fluctuations are given by
\begin{align}
  \Lcal^{(2)}_{\eff}
  &=
  \frac{f^2}{2}(\partial_{\mu} \delta\alpha)^2
  - \frac{f^2}{2} \mu^2_I \sin^2\overline{\alpha} (\delta\alpha)^2
  + \frac{f^2\sin^2\overline{\alpha}}{2}(\partial_{\mu}\varphi)^2
  \notag \\
  &\quad + 2 f^2\mu_I \sin\overline{\alpha}\cos\overline{\alpha}
  (\delta\alpha)\partial_0\varphi
  \notag \\
  &\quad
  + \frac{f^2\sin^2\overline{\alpha}}{2}
  \left[
   (\partial_{\mu}\zeta)^2 - \mu_I^2 \zeta^2
  \right].
  \label{eq:Leff-quadratic}
\end{align}
The $\zeta$ mode has mass $|\mu_I|$, which continuously connects to the $\pi^0$ mass at the phase boundary $|\mu_I|=m_\pi$.
The fluctuation mode $\delta\alpha$ has finite mass $|\mu_I| \sin\overline{\alpha}$
for $|\mu_I|>m_\pi$, while $\varphi$ is massless.
Remarkably, the $\delta\alpha$ mode couples to $\varphi$ through a time derivative.
This type of coupling is a consequence of introducing $\mu_I$,
which reduces Lorentz symmetry to three-dimensional rotational symmetry.
We also present $\Lcal_{\eff}^{(3)}$ for later use:
\begin{align}
  \Lcal^{(3)}_{\eff}
  &=
  f^2\sin\overline{\alpha}\cos\overline{\alpha}
  \left( \delta\alpha(\partial_\mu\zeta)^2
       + \delta\alpha(\partial_\mu\varphi)^2 \right)
  \notag \\
  &\quad + f^2\mu_I
  \left(\cos(2\overline{\alpha}) \delta\alpha^2(\partial_0 \varphi)
     - \sin^2\overline{\alpha}\,\zeta^2 (\partial_0\varphi) \right)
  \notag \\
  &\quad
  - f^2\mu_I^2 \sin\overline{\alpha}\cos\overline{\alpha}
    \delta\alpha \zeta^2
  - \frac{f^2m^2_\pi\sin\overline{\alpha}}{2} \delta\alpha^3.
  \label{eq:Leff-cubic}
\end{align}

The on-shell dispersion relations are obtained by diagonalizing $\Lcal_{\eff}^{(2)}$
in terms of $\delta\alpha$ and $\varphi$. 
The coupled inverse Green's function for $\delta\alpha$ and $\varphi$ in momentum space reads
\begin{align}
    K(\omega,\bk) =
    f^2
    \begin{pmatrix}
        \omega^2 - \bk^2 - \mu_I^2 \sin^2\overline{\alpha}
        &
        - 2 \rmi \mu_I \sin\overline{\alpha}\cos\overline{\alpha} \omega \\
        2 \rmi \mu_I \sin\overline{\alpha}\cos\overline{\alpha} \omega
        &
        \sin^2\overline{\alpha}(\omega^2 - \bk^2)
    \end{pmatrix}.
\end{align}
The condition $\det K(\omega,\bk)=0$ then gives the following dispersion relations:
\begin{align}
    \omega_\pm^2(\bk)
    =
    \bk^2
    +
    \frac{M_+^2}{2}
    \pm
    \frac{1}{2}
    \sqrt{
    M_+^4
    +
    16\mu_I^2\cos^2\overline{\alpha}\,\bk^2
    },
\end{align}
where
\begin{align}
    M_+ = |\mu_I| \sqrt{1+3\cos^2\overline{\alpha}}.
\end{align}
The rest masses of the two modes are given by~\cite{Kogut:2001id,Andersen:2023ofv}
\begin{align}
    \omega_+(\bk=0) = M_+,\quad \omega_-(\bk=0) = 0.
\end{align}

\begin{figure}[t]
 \begin{center}
  \includegraphics[width=0.9\linewidth]{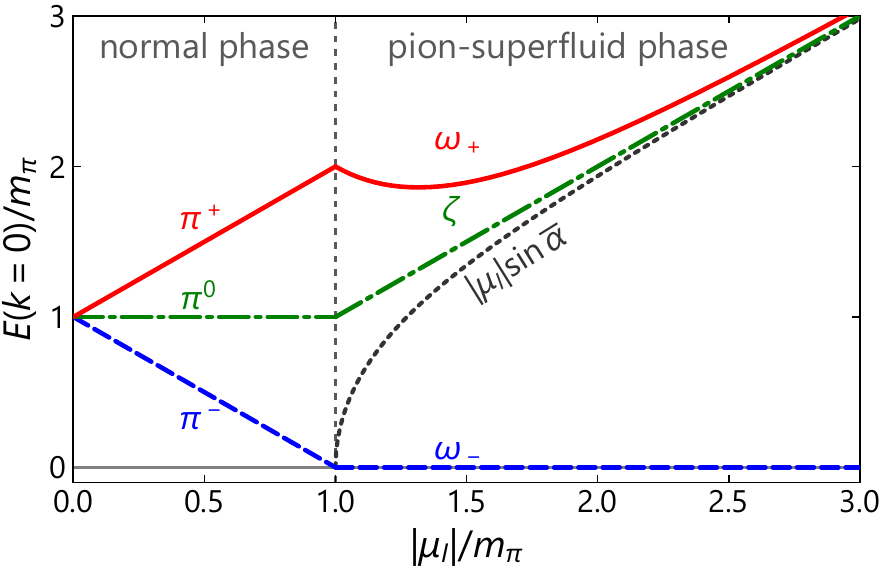}
 \end{center}
 \caption{
 Rest energies of the pion and pion-like modes as functions of
 the normalized isospin chemical potential $|\mu_I|/m_\pi$ at leading order in chiral EFT.
 In the normal phase, the solid, dash-dotted, and dashed lines
 represent $\pi^+$, $\pi^0$, and $\pi^-$.
 In the superfluid phase, the lines correspond to the gapped modes, $\omega_+$ and $\zeta$, and the gapless mode, $\omega_-$, respectively.
 The mass of the $\delta\alpha$ mode, $|\mu_I|\sin\overline{\alpha}$,
 is also shown for comparison.
 }
\label{fig:mass_pion}
\end{figure}

The rest masses as functions of $|\mu_I|$ are shown in Fig.~\ref{fig:mass_pion}, together with the static energies of the pions in the normal phase.
The rest masses in the superfluid phase are continuously connected to
the $\pi^{\pm}$ rest masses at $|\mu_I|=m_\pi$.
The $\zeta$ mass, or $|\mu_I|$, is also shown and is connected to the neutral pion mass.
Although the mass spectra are connected across the phases,
one should keep in mind that the modes in the superfluid phase,
or the $\U(1)_I$-broken phase, are not eigenstates of isospin.

The low-momentum expansion of the dispersion relations
results in
\begin{align}
    \omega_+^2(\bk)
    &=
    M^2_+
    +
    \kappa_{+}^2 \bk^2
    -
    \frac{
    16\mu_I^4\cos^4\overline{\alpha}
    }{
    M^6_+
    }\bk^4
    +\mathcal O(\bk^6),
    \label{eq:omega+}
    \\
    \omega_-^2(\bk)
    &=
    c_s^2 \bk^2
    +
    \frac{
    16\mu_I^4\cos^4\overline{\alpha}
    }{
    M^6_+
    }\bk^4
    +\mathcal O(\bk^6),
    \label{eq:omega-}
\end{align}
where
\begin{align}
    \kappa_+^2 = \frac{
    1+7\cos^2\overline{\alpha}
    }{
    1+3\cos^2\overline{\alpha}
    }
    =
    \frac{
    \mu_I^4 + 7 m^4_\pi
    }{
    \mu_I^4 + 3 m^4_\pi
    }.
\end{align}
The squared speed of sound is given as~\cite{Son:2000by,Carignano:2016lxe,Andersen:2023ivj}
\begin{align}
    c_s^2 &= \frac{
    \sin^2\overline{\alpha}
    }{
    1+3\cos^2\overline{\alpha}
    }
    = \dfrac{\mu^4_I - m^4_\pi}{\mu_I^4 + 3 m^4_\pi}.
    \label{eq:cs}
\end{align}
The value of the sound speed $c_s$ controls how the low-energy phonon mode behaves:
For $|\mu_I|\approx m_\pi$, the sound speed approaches zero,
and the $k^4$ term in Eq.~\eqref{eq:omega-} governs the dispersion relation.
This results in the non-relativistic dispersion $\omega^2 \propto k^4$.
For $|\mu_I|>m_\pi$, the sound speed becomes finite, and a momentum window emerges in which the linear dispersion $\omega^2 \simeq c_s^2 k^2$ provides a good approximation.

We can integrate out the amplitude mode to capture the low-energy physics governed by the gapless mode.
We use the Euler--Lagrange equation for $\delta\alpha$,
\begin{align}
    \partial_\mu \dfrac{\partial \Lcal_{\eff}}{\partial (\partial_\mu \delta\alpha)}
    =
    \dfrac{\partial \Lcal_{\eff}}{\partial \delta\alpha}.
\end{align}
Using the expansion in Eq.~\eqref{eq:Leff-all}, the formal solution for $\delta\alpha$ is obtained as
\begin{align}
    \delta\alpha
    &=
    \dfrac{2\cos{\overline{\alpha}}}{\mu_I\sin{\overline{\alpha}}} \partial_0 \varphi
    - \dfrac{2\cos\overline{\alpha}}{\mu_I^2 \sin^3(\overline{\alpha})}(\partial_0\varphi)^2
    \notag \\
    &\quad
    - \dfrac{\cos{\overline{\alpha}}}{\mu_I^2\sin{\overline{\alpha}}} ((\partial_0\varphi)^2 + (\bnab\varphi)^2)
    \notag \\
    &\quad
    + \dfrac{\cos\overline{\alpha}}{\mu_I^2 \sin\overline{\alpha}}((\partial_\mu\zeta)^2-\mu_I^2\zeta^2)
    + \cdots.
    \label{eq:alpha-EOM}
\end{align}
The omitted terms contain higher-order fields and derivatives.
Here, we have retained terms up to quadratic order in the fields,
which will be needed for the leading-order description of
the neutron--neutron interaction discussed in Sec.~\ref{sec:nn-interaction}.
The quadratic Lagrangian~\eqref{eq:Leff-quadratic} at leading-derivative order leads to
\begin{align}
    \Lcal^{(2)}_{\varphi}
    \simeq \dfrac{f^2\sin^2\overline{\alpha}}{2c_s^2}
    \left[(\partial_0 \varphi)^2 - c_s^2 (\bnab \varphi)^2 \right].
    \label{eq:Leff-phonon}
\end{align}
The squared speed of sound is identical to that in Eq.~\eqref{eq:cs}.
The leading-order dispersion relation of $\varphi$ then agrees with that of the on-shell gapless mode in Eq.~\eqref{eq:omega-}.
We therefore identify $\varphi$ as the superfluid phonon.

\section{Phonon--nucleon Lagrangian and single-nucleon properties}\label{sec:nucleon-in-superfluid}

In this section, we derive the phonon--nucleon Lagrangian in the heavy-baryon formalism and investigate single-nucleon properties in the pion-superfluid phase.
In Sec.~\ref{sec:coset}, we first introduce the coset representative for the pion fields.
Using this construction, we derive the effective Lagrangian describing nucleons interacting with the superfluid phonon in Sec.~\ref{sec:phonon-nucleon-Lagrangian}.
Finally, in Sec.~\ref{sec:single-nucleon}, we examine single-nucleon properties, including the nucleon energy shifts and the proton decay width.

\subsection{Reparametrization using the coset}\label{sec:coset}

To incorporate nucleon degrees of freedom, it is convenient to reformulate the pion sector in terms of the coset representative
\begin{equation}
 (u^{-1},u)\in
 [\SU(2)_R \times \SU(2)_L] /\SU(2)_V,
\end{equation}
which is related to the chiral field $U$ by $U=u^2$.
Under $(g_R,g_L)\in\SU(2)_R \times \SU(2)_L$, the coset representative transforms as
\begin{align}
 (u^{-1},u) &\to (g_L u^{-1} h^{-1}, g_R u h^{-1}),
 \notag \\
 u &\to g_R u h^{-1} = h u g_L^{-1}.
\end{align}
Here, $h(x)\in\SU(2)_V$ is a compensator determined by  $g_{R,L}$ and $u(x)$. 
Combining the two equivalent transformation laws for $u$ reproduces the chiral transformation of $U$:
\begin{equation}
 U = u^2 \to 
 (g_R u h^{-1}) (h u g_L^{-1}) = g_R U g_L^{-1}.
\end{equation}

We further introduce the parallel and perpendicular components of the gauged Maurer--Cartan 1-form by
\begin{subequations}\label{eq:MC-1-form-def}
 \begin{align}
  \alpha_{\mu\para} 
  &
  = \frac{1}{2\rmi} 
  \left[ 
   u (\partial_\mu - \rmi L_\mu) u^{-1} 
   + u^{-1} (\partial_\mu - \rmi R_\mu) u
  \right],
  \\
  \alpha_{\mu\perp} 
  &
  = \frac{1}{2\rmi} 
  \left[ 
   u (\partial_\mu - \rmi L_\mu) u^{-1} 
   - u^{-1} (\partial_\mu - \rmi R_\mu) u
  \right].
  \end{align}
\end{subequations}
Under $\SU(2)_R \times \SU(2)_L$ symmetry, these components
transform as
\begin{subequations}\label{eq:MC-transformation-rule}
\begin{align}
 \alpha_{\mu\para} 
 &\to h \alpha_{\mu\para} h^{-1} + \rmi^{-1} h \partial_\mu h^{-1},  
 \\
 \alpha_{\mu\perp} 
 &\to h \alpha_{\mu\perp} h^{-1}.
\end{align}
\end{subequations}
Thus, $\alpha_{\mu\para}$ behaves as an $\SU(2)_V$ connection, whereas $\alpha_{\mu\perp}$ transforms homogeneously in the adjoint representation.

We parameterize the coset representative as
\begin{equation}
 u = a \bm{1}_{2\times 2} + \rmi b^a \tau_a, \quad
 \begin{cases}
  a = \cos \beta, \\
  b^1 = \sin\beta \cos\zeta \cos\varphi, \\
  b^2 = \sin\beta \cos\zeta \sin\varphi, \\ 
  b^3 = \sin\beta \sin\zeta,
 \end{cases}
 \label{eq:coset-superfluid-phase}
\end{equation}
where we define $\beta := \alpha/2$.

\subsection{Phonon--nucleon Lagrangian}
\label{sec:phonon-nucleon-Lagrangian}

Using the coset construction introduced above,
we now incorporate nucleons in the pion-superfluid phase.
We first derive the Lagrangian involving the amplitude and phonon modes and then obtain the effective phonon--nucleon Lagrangian by integrating out the amplitude mode.

In the heavy-baryon limit, the leading-order effective Lagrangian for the proton $p$ and neutron $n$ is given by
\begin{equation}
 \Lcal_{N\pi}
 = N^\dag \rmi 
 (\partial_0 
 + \rmi \alpha_{0 \para} ) N
 + g_A N^\dag \sigma^i \alpha_{i\perp} N ,
 \label{eq:Npi-starting-Lag}
\end{equation}
where we define the static nucleon field $N = (p,n)^\top$, which transforms as an isospin $I=1/2$ doublet, $N \to h N$.
Thanks to the transformation rule of the Maurer--Cartan 1-form~\eqref{eq:MC-transformation-rule},
we can easily find $\Lcal_{N\pi}$ respecting the $\SU(2)_R \times \SU(2)_L$ chiral symmetry.

Let us derive the explicit form of the Maurer--Cartan forms~\eqref{eq:MC-1-form-def}.
We keep only the $\varphi$ and $\delta\alpha$ degrees of freedom and neglect $\zeta$, which does not contribute to the phonon--nucleon interactions considered below at the order of interest.
Then, substituting Eqs.~\eqref{eq:background-gauge} and
\eqref{eq:coset-superfluid-phase} at $\zeta=0$ into the Maurer--Cartan forms
\eqref{eq:MC-1-form-def} gives
\begin{subequations}
\begin{align}
 \alpha_{\mu\para}
 &=
 \left[
  \sin^2\left(\frac{\overline{\alpha}+\delta\alpha}{2}\right)(\partial_\mu \varphi + V^I_\mu)
  -\frac{1}{2}V_\mu^I
 \right]\tau_3,
 \\
 \alpha_{\mu\perp}
 &=
 -\frac{1}{2}(\partial_\mu\delta\alpha)T_\varphi
 \notag \\
 &\qquad
 -\frac{1}{2}\sin(\overline{\alpha}+\delta\alpha)(\partial_\mu \varphi + V^I_\mu)T_{d\varphi},
\end{align}
\label{eq:MC-deltaalpha-phi}
\end{subequations}
where we define
\begin{align}
 T_\varphi&:= \cos\varphi\,\tau_1+\sin\varphi\,\tau_2,\\
 T_{d\varphi}&:= -\sin\varphi\,\tau_1+\cos\varphi\,\tau_2.
\end{align}
We obtain the Maurer--Cartan forms for the low-energy phonon
by eliminating $\delta\alpha$ from Eq.~\eqref{eq:MC-deltaalpha-phi}
using its equation of motion~\eqref{eq:alpha-EOM} at $\zeta=0$.
Keeping the terms needed to calculate the neutron--neutron potential, we find
\begin{align*}
 \alpha_{0\para}
 &=
 \Bigg[
 -\frac{\mu_I\cos\overline{\alpha}}{2}
 +\cos^2\frac{\overline{\alpha}}{2}\,\partial_0\varphi
 \\
 &\qquad
 -\frac{\cos\overline{\alpha}}{2\mu_I}
 \left[
  (\partial_0\varphi)^2
  +(\bnab\varphi)^2
 \right]
 \Bigg]\tau_3
 +\mathcal O(\partial^3),
 \\
 \alpha_{i\perp}
 &=-\frac{\sin\overline{\alpha}}{2}
 (\partial_i\varphi)T_{d\varphi}
 +\mathcal O(\partial^2).
\end{align*}
By substituting these expressions into Eq.~\eqref{eq:Npi-starting-Lag},
applying the rescaling (for $|\mu_I| > m_\pi$ to ensure $\sin{\overline{\alpha}}\ne 0$)
\begin{align}
    \delta \alpha \to \dfrac{\delta \alpha}{f}, \quad
    \varphi \to \dfrac{c_s \varphi}{f\sin\overline{\alpha}},
    \label{eq:rescaling}
\end{align}
and combining the result with the phonon Lagrangian~\eqref{eq:Leff-phonon},
we obtain the effective phonon--nucleon Lagrangian
\begin{align}
\Lcal_{\eff}
&=
\frac{1}{2}
\left[
(\partial_0\varphi)^2
-c_s^2(\bnab\varphi)^2
\right]
\notag\\
&\quad +p^\dagger
\left(
\rmi\partial_0
+\frac{\mu_I\cos\overline{\alpha}}{2}
\right)p
+n^\dagger
\left(
\rmi\partial_0
-\frac{\mu_I\cos\overline{\alpha}}{2}
\right)n
\notag\\
&\quad + \rmi c_s g
\left(
\rme^{-\rmi\frac{c_s}{f\sin\overline{\alpha}}\varphi}
p^\dagger\bm{\sigma}n
-
\rme^{\rmi\frac{c_s}{f\sin\overline{\alpha}}\varphi}
n^\dagger\bm{\sigma}p
\right)
\cdot\bnab\varphi
\notag \\
&\quad +\frac{c_s \cos^2 \frac{\overline{\alpha}}{2}}
{f\sin\overline{\alpha}}
(n^\dagger n-p^\dagger p)\partial_0\varphi
\notag\\
&\quad + c_s^2 \kappa_{\alpha}
(n^\dagger n-p^\dagger p)
\left[
(\partial_0\varphi)^2
+(\bnab\varphi)^2
\right]
\notag \\
&\quad + \cdots,
\label{eq:Leff-nucleon-phonon}
\end{align}
with couplings
\begin{align}
    g = \dfrac{g_A}{2f},\quad
    \kappa_{\alpha} = \frac{\cos\overline{\alpha}
    }{2f^2 (-\mu_I) \sin^2\overline{\alpha}}.
    \label{eq:couplings-def}
\end{align}
Since we restrict ourselves to $\mu_I<0$ throughout this paper,
$\kappa_\alpha$ is always positive.
The omitted terms contain higher-derivative and/or higher-order field contributions.

We summarize the Feynman rules for the phonon--nucleon Lagrangian \eqref{eq:Leff-nucleon-phonon}.
The first two lines of Eq.~\eqref{eq:Leff-nucleon-phonon} lead to the free propagators for the phonon, proton, and neutron,
\begin{align}
  \rmi G_\varphi (k) &= 
  \scalebox{0.8}{
  \begin{tikzpicture}[baseline=(o.base)]
   \begin{feynhand}
    \vertex (o) at (0,-0.1) {};
    \vertex (b) at (1.0,0) {};
    \vertex [dot] at (1.0,0) {}; 
    \vertex (a) at (-1.0,0) {};
    \vertex [dot] at (-1.0,0) {}; 
    \propag [sca, mom={[arrow shorten=0.3] $k$}] (a) to (b);
   \end{feynhand}
  \end{tikzpicture}}
  = \frac{\rmi}{k_0^2 - c_s^2 \bk^2 + \rmi \epsilon},
  \\
  \rmi G_{p} (k) &=
  \scalebox{0.8}{
  \begin{tikzpicture}[baseline=(o.base)]
   \begin{feynhand}
    \vertex (o) at (0,-0.1) {};
    \vertex (a) at (-1.0,0);
    \vertex (b) at (1.0,0);
    \node at (0,0.4) {$k$};
    \propag [double, double distance=1.5pt, with arrow=0.5] (a) to (b);
    \vertex [dot] at (1.0,0) {}; 
    \vertex [dot] at (-1.0,0) {}; 
   \end{feynhand}
  \end{tikzpicture}}
  = \frac{\rmi}{k_0 + \frac{\mu_I \cos \overline{\alpha}}{2} + \rmi \epsilon }, \quad
  \\
  \rmi G_{n} (k) &= 
  \scalebox{0.8}{
  \begin{tikzpicture}[baseline=(o.base)]
   \begin{feynhand}
    \vertex (o) at (0,-0.1) {};
    \vertex (b) at (1.0,0) {};
    \vertex (a) at (-1.0,0) {};
    \node at (0,0.4) {$k$};
    \propag [with arrow =0.5] (a) to (b);
    \vertex [dot] at (1.0,0) {}; 
    \vertex [dot] at (-1.0,0) {}; 
   \end{feynhand}
  \end{tikzpicture}}
  = \frac{\rmi}{k_0 - \frac{\mu_I \cos \overline{\alpha}}{2} + \rmi \epsilon }.
\end{align}
Note that the proton and neutron propagators contain the tree-level static energy shifts, which we will discuss in the next subsection.

\begin{figure}[t]
 \centering
 \begin{tabular}{@{}c@{\qquad}c@{}}
 % axial-vector vertices
  \scalebox{0.8}{
  \begin{tikzpicture}[baseline=(o.base)]
   \begin{feynhand}
    \vertex (o) at (0,-0.1) {};
    \vertex (f2) at (1.5,0) {};
    \vertex (f1) at (-1.5,0) {};
    \vertex (v) [dot] at (0,0) {};
    \vertex (d) at (0,1.5) {};
    \node at (0,-0.3) {$\sigma^i$};
    \propag [with arrow=0.5] (f1) to (v);
    \propag [double, double distance=1.5pt, with arrow=0.5] (v) to (f2);
    \propag [sca, mom'={[arrow shorten=0.3] $k$}] (d) to (v);
   \end{feynhand}
  \end{tikzpicture}}
  &
  \scalebox{0.8}{
  \begin{tikzpicture}[baseline=(o.base)]
   \begin{feynhand}
    \vertex (o) at (0,-0.1) {};
    \vertex (f2) at (1.5,0) {};
    \vertex (f1) at (-1.5,0) {};
    \vertex (v) [dot] at (0,0) {};
    \vertex (d) at (0,1.5) {};
    \node at (0,-0.3) {$\sigma^i$};
    \propag [double, double distance=1.5pt, with arrow=0.5] (f1) to (v);
    \propag [with arrow=0.5] (v) to (f2);
    \propag [sca, mom'={[arrow shorten=0.3] $k$}] (d) to (v);
   \end{feynhand}
  \end{tikzpicture}}
  \\[1ex]
  $\displaystyle
   = -\rmi c_s g\,\sigma^i k_i
  $
  &
  $\displaystyle
   = \rmi c_s g\,\sigma^i k_i
  $
  \\[3ex]

  % density vertex
  \scalebox{0.8}{
  \begin{tikzpicture}[baseline=(o.base)]
   \begin{feynhand}
    \vertex (o) at (0,-0.1) {};
    \vertex (f2) at (1.5,0) {};
    \vertex (f1) at (-1.5,0) {};
    \vertex [densityvertex] (v) at (0,0) {};
    \vertex (d) at (0,1.5) {};
    \propag [with arrow=0.5] (f1) to (v);
    \propag [fer] (v) to (f2);
    \propag [sca, mom'={[arrow shorten=0.3] $k$}] (d) to (v);
   \end{feynhand}
  \end{tikzpicture}}
  &
  \scalebox{0.8}{
  \begin{tikzpicture}[baseline=(o.base)]
   \begin{feynhand}
    \vertex (o) at (0,-0.1) {};
    \vertex (f2) at (1.5,0) {};
    \vertex (f1) at (-1.5,0) {};
    \vertex [densityvertex] (v) at (0,0) {};
    \vertex (d) at (0,1.5) {};
    \propag [double, double distance=1.5pt, with arrow=0.5] (f1) to (v);
    \propag [double, double distance=1.5pt, with arrow=0.5] (v) to (f2);
    \propag [sca, mom'={[arrow shorten=0.3] $k$}] (d) to (v);
   \end{feynhand}
  \end{tikzpicture}}
  \\
  $\displaystyle
   = \frac{c_s \cos^2 \frac{\overline{\alpha}}{2}}{f\sin\overline{\alpha}}k_0
  $
  &
  $\displaystyle
   = -\frac{c_s \cos^2 \frac{\overline{\alpha}}{2}}{f\sin\overline{\alpha}}k_0
  $
  \\[3ex]

  % amplitude-mode induced vertex
  \scalebox{0.8}{
  \begin{tikzpicture}[baseline=(o.base)]
   \begin{feynhand}
    \vertex (o) at (0,-0.1) {};
    \vertex (f2) at (1.5,0) {};
    \vertex (f1) at (-1.5,0) {};
    \vertex [kappavertex] (v) at (0,0) {$\kappa_\alpha$};
    \vertex (d1) at (0.5,1.5) {};
    \vertex (d2) at (-0.5,1.5) {};
    \node at (0.75,0.75) {$k$};
    \node at (-0.75,0.75) {$q$};
    \propag [fer] (f1) to (v);
    \propag [fer] (v) to (f2);
    \propag [sca, mom={[arrow shorten=0.3]}] (d1) to (v);
    \propag [sca, mom'={[arrow shorten=0.3]}] (d2) to (v);
   \end{feynhand}
  \end{tikzpicture}}
  &
  \scalebox{0.8}{
  \begin{tikzpicture}[baseline=(o.base)]
   \begin{feynhand}
    \vertex (o) at (0,-0.1) {};
    \vertex (f2) at (1.5,0) {};
    \vertex (f1) at (-1.5,0) {};
    \vertex [kappavertex] (v) at (0,0) {$\kappa_\alpha$};
    \vertex (d1) at (0.5,1.5) {};
    \vertex (d2) at (-0.5,1.5) {};
    \node at (0.75,0.75) {$k$};
    \node at (-0.75,0.75) {$q$};
    \propag [double, double distance=1.5pt, with arrow=0.5] (f1) to (v);
    \propag [double, double distance=1.5pt, with arrow=0.5] (v) to (f2);
    \propag [sca, mom={[arrow shorten=0.3]}] (d1) to (v);
    \propag [sca, mom'={[arrow shorten=0.3]}] (d2) to (v);
   \end{feynhand}
  \end{tikzpicture}}
  \\[1ex]
  $\displaystyle
   = -2\rmi c_s^2\kappa_\alpha
   (k_0q_0+\bk\cdot\bq)
  $
  &
  $\displaystyle
   = 2\rmi c_s^2\kappa_\alpha
   (k_0q_0+\bk\cdot\bq)
  $
 \end{tabular}
 \caption{
    Feynman rules for the nucleon and superfluid phonon interaction.
    The solid line denotes the neutron, the double line the proton, and the dashed line the superfluid phonon.
 }
 \label{fig:Feynman-rule-2-flavor}
\end{figure}
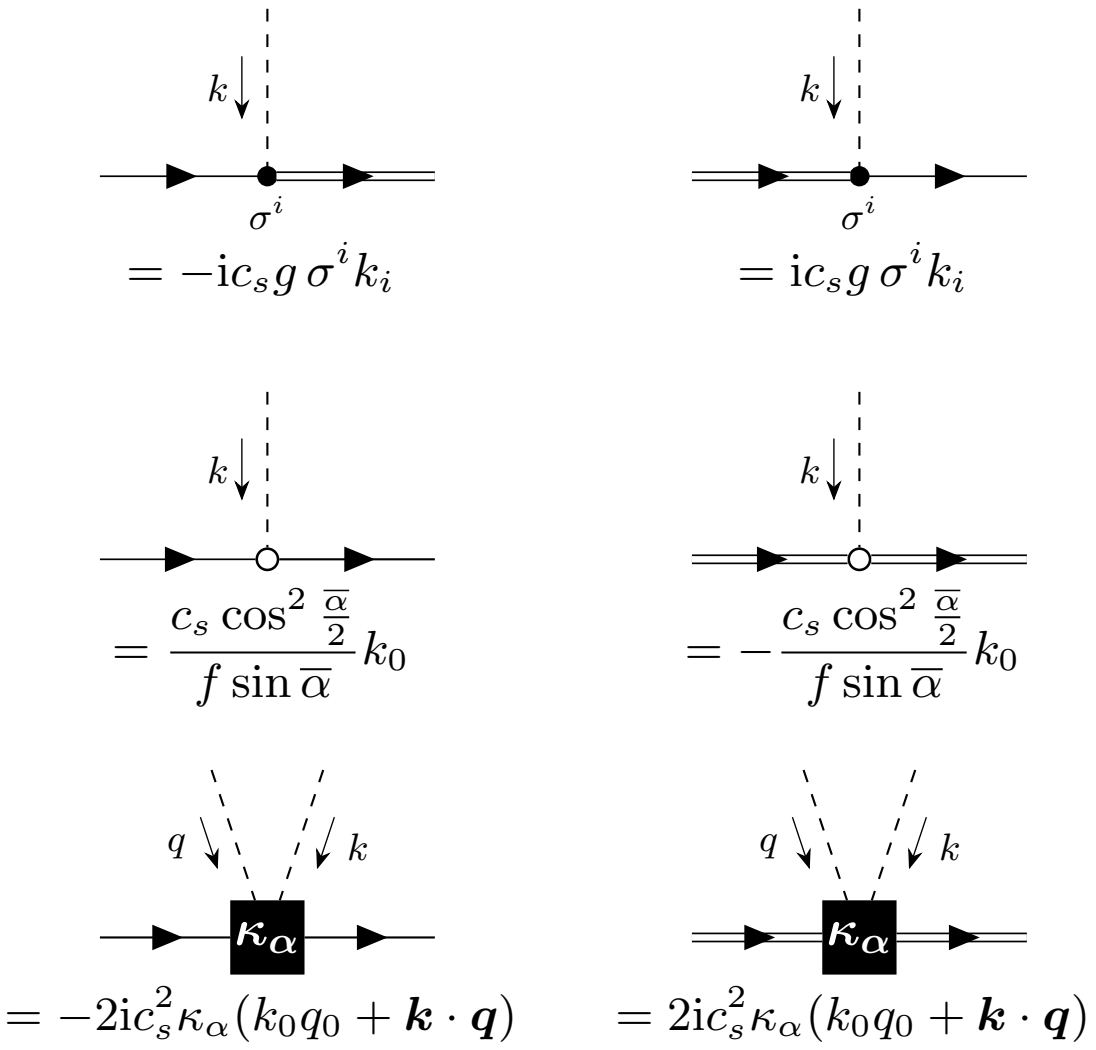

The other part of the effective Lagrangian \eqref{eq:Leff-nucleon-phonon} describes the leading interaction.
The third line describes the spin-dependent $p$-wave coupling that converts a proton into a neutron and vice versa.
Its coupling $g=g_A/(2f)$ is fixed by the axial-vector coupling in the normal phase, while the explicit $c_s$ dependence arises from the canonical normalization of the phonon field.
The fourth line describes the coupling between the nucleon isospin density
and the time derivative of the phonon field, whose coefficient receives an additional contribution from integrating out $\delta\alpha$.
The last term arises solely from integrating out $\delta\alpha$, which couples to both the nucleon isospin density and the derivatives of the phonon field.
The Feynman rules for these interactions are summarized in Fig.~\ref{fig:Feynman-rule-2-flavor}.

The form of the leading neutron--neutron--phonon coupling can also be understood from symmetry.
The effective Lagrangian is invariant under the global $\U(1)_I$ transformation,
$\varphi \to \varphi+\theta$. 
This shift symmetry requires $\varphi$ to appear only through its derivatives.
With one spatial derivative of $\varphi$, a rotationally invariant term can be constructed as $n^\dagger\bsigma\cdot(\bnab\varphi)n$.
This term is odd under the modified parity transformation~\eqref{eq:parity-modified} and is thus forbidden by $\widetilde{P}$ invariance.
The only allowed one-phonon coupling at this derivative order is therefore
$n^\dagger(\partial_0\varphi)n$.

The modified-parity $\tilde{P}$ symmetry also explains
why there is no proton--neutron mixing term in
the Lagrangian~\eqref{eq:Leff-nucleon-phonon},
although isospin is no longer a good quantum number
due to the spontaneous breaking of $\U(1)_I$ symmetry.
The upper and lower components of a nucleon spinor
transform with opposite signs within the Dirac representation.
The $\tilde{P}$ symmetry thus allows mixing between
the upper component of the neutron and the lower component of the proton
and vice versa.
Indeed, such mixing arises from the axial-vector coupling
in the relativistic formalism~\cite{Birse:2001sn}.
If one takes the static-baryon limit, however,
only the upper spinor is retained, and such mixing vanishes.

For nucleons at finite momentum, the upper spinor components
can also form states of odd orbital parity, allowing mixing
between the upper components of the proton and neutron.
Such mixing is manifest in the relativistic formulation~\cite{Birse:2001sn}.
Here, we consider only external baryons at rest, but
this momentum dependence may become significant in systems
at finite nucleon density, where nucleons carry finite momenta.
We leave its investigation for future work.

\subsection{Single-nucleon properties}
\label{sec:single-nucleon}

Let us now investigate single-nucleon properties.
From the nucleon propagators, we obtain the tree-level static-energy (mass) shifts of the proton and neutron as
\begin{subequations}\label{eq:mass-shift-nucleon}
\begin{align}
 \delta m_p 
 &= 
 - \frac{\mu_I \cos \overline{\alpha}}{2} = 
 \begin{cases}
  - \dfrac{\mu_I}{2} \text{ for } |\mu_I| \leq m_\pi,
  \\
  - \dfrac{m_\pi^2}{2 \mu_I} \text{ for } |\mu_I| > m_\pi,
 \end{cases}
 \\
 \delta m_n 
 &= 
 \frac{\mu_I \cos \overline{\alpha}}{2} = 
 \begin{cases}
  \dfrac{\mu_I}{2} \text{ for } |\mu_I| \leq m_\pi,
  \\
  \dfrac{m_\pi^2}{2 \mu_I} \text{ for } |\mu_I| > m_\pi,
 \end{cases}
\end{align}
\end{subequations}
where we used Eq.~\eqref{eq:vacuum-gs} for the value of $\cos\overline{\alpha}$ in each case.
These expressions reproduce the known results in the literature (see, e.g., Ref.~\cite{Son:2000xc}).
For $\mu_I<0$, the neutron becomes lighter than the proton.

We note that Birse \textit{et al.}~\cite{Birse:2001sn} investigated
the nucleon dispersion relations in a relativistic formulation.
They found that, at sufficiently large $|\mu_I|$,
the lower-energy branch has an energy minimum at nonzero momentum.
This momentum dependence is absent in the leading-order static
approximation adopted here, in which we compare the nucleon energies
at zero momentum.
In particular, momentum-dependent proton--neutron mixing enters
only at subleading order in the inverse-nucleon-mass expansion.
An analysis of finite-momentum nucleon dynamics is beyond the scope
of this paper.

For comparison, it is instructive to contrast the nucleon-energy shifts
with those of higher-isospin baryons.
In particular, among the $\Delta$ baryons, the $\Delta^-$ has the most negative isospin projection, $I_3=-3/2$, and thus receives the largest downward energy shift for $\mu_I<0$.
In Ref.~\cite{Son:2000xc}, the mass of the $\Delta^-$ is also given as $\delta m_{\Delta^-} = \frac{3}{2} \mu_I \cos\overline{\alpha}$.

\begin{figure}[t]
 \begin{center}
  \includegraphics[width=0.8\linewidth]{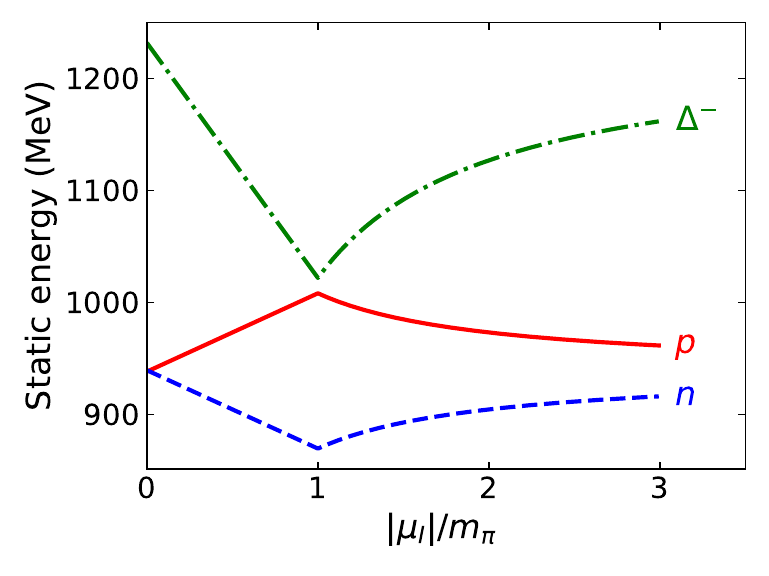}
 \end{center}
 \caption{
    Static energies for the neutron, proton, and $\Delta^-$ as functions of the isospin chemical potential.
 }
\label{fig:massSU2}
\end{figure}

Figure~\ref{fig:massSU2} shows the resulting static energies of the neutron, proton, and $\Delta^-$ as functions of $\mu_I$.
Although the $\Delta^-$ mass decreases rapidly with increasing $|\mu_I|$ in the normal phase, it does not become lighter than the neutron.
Therefore, the lightest baryonic degrees of freedom remain the neutron and proton, justifying our focus on the nucleon sector.

The proton--neutron energy splitting grows linearly with $|\mu_I|$ in the normal phase, since the isospin chemical potential directly couples to the nucleon isospin density.
In the superfluid phase, however, the energy splitting exhibits a nonlinear dependence on $|\mu_I|$ and formally approaches zero in the limit $|\mu_I| \to \infty$.
This is because the pion condensate modifies the coupling of the isospin chemical potential to the nucleons through the Maurer--Cartan form; see Eqs.~\eqref{eq:Npi-starting-Lag} and \eqref{eq:MC-deltaalpha-phi}.
The coefficient of the $\tau_3$ component in $\alpha_{0\parallel}$
is reduced by a factor of $\cos\overline{\alpha}$, which leads to a decreasing proton--neutron energy splitting as $|\mu_I|$ increases.

Next, we investigate the proton decay width to examine the stability of the proton state.
The static-energy shifts~\eqref{eq:mass-shift-nucleon} indicate that the proton has a higher static energy than the neutron for $\mu_I<0$, allowing the proton to decay.
In the pion-superfluid phase,
such a low-energy decay process is dominated by the emission of a superfluid phonon.
The corresponding decay rate is determined by the squared one-phonon emission amplitude, which can be evaluated diagrammatically as
\begin{equation}
 \left|
 \scalebox{0.8}{
  \begin{tikzpicture}[baseline=(o.base)]
   \begin{feynhand}
    \vertex (o) at (0,0.2) {};
    \vertex (f2) at (1.3,0) {};
    \vertex (f1) at (-1.3,0) {};
    \vertex (v) [dot] at (0,0) {};
    \vertex (d) at (1,1) {};
    \node at (-0.75,-0.4) {$p$};
    \node at (0.75,-0.4) {$n$};
    \node at (0,-0.4) {$\sigma^i$};
    \propag [double, double distance=1.5pt, with arrow=0.5] (f1) to (v);
    \propag [with arrow=0.5] (v) to (f2);
    \propag [sca] (v) to (d);
   \end{feynhand}
  \end{tikzpicture}}
 \right|^2
 = \im 
 \left[
 \hspace{-5pt}
 \scalebox{0.8}{
  \begin{tikzpicture}[baseline=(o.base)]
   \begin{feynhand}
    \vertex (o) at (0,0.2) {};
    \vertex (f1) at (-1.75,0) {};
    \vertex (f2) at (1.75,0) {};
    \vertex (v1) [dot] at (-0.9,0) {};
    \vertex (v2) [dot] at (0.9,0) {};
    \propag [double, double distance=1.5pt, with arrow=0.5] (f1) to (v1);
    \propag [double, double distance=1.5pt, with arrow=0.5] (v2) to (f2);
    \propag [fer] (v1) to (v2);
    \propag [sca] (v1) to [out=90,in=90, looseness=1.6] (v2);
   \end{feynhand}
  \end{tikzpicture}}
  \right]
  ,
\end{equation}
where we used the cutting rule that relates the squared amplitude to the imaginary part of the corresponding self-energy diagram.

With the Feynman rules in Fig.~\ref{fig:Feynman-rule-2-flavor}, the one-loop proton self-energy is given by
\begin{align}
  - \rmi \Sigma_p (k) 
  &=
  \scalebox{1.0}{
  \begin{tikzpicture}[baseline=(o.base)]
   \begin{feynhand}
    \vertex (o) at (0,0.2) {};
    \vertex (f1) at (-1.75,0) {};
    \vertex (f2) at (1.75,0) {};
    \vertex (v1) [dot] at (-0.9,0) {};
    \vertex (v2) [dot] at (0.9,0) {};
    \node at (-1,-0.4) {$\sigma^i$};
    \node at (1,-0.4) {$\sigma^j$};
    \node at (0,-0.4) {$k-\ell$};
    \propag [double, double distance=1.5pt, with arrow = 0.5] (v2) to (f2);
    \propag [double, double distance=1.5pt, with arrow = 0.5] (f1) to (v1);
    \propag [fer] (v1) to (v2);
    \propag [sca, mom={[arrow shorten=0.25] $\ell$}] (v1) to [out=90,in=90, looseness=1.6] (v2);
   \end{feynhand}
  \end{tikzpicture}}
  \notag \\
  &= 
   \left( c_s g \right)^2
  \int \frac{\dd^4 \ell}{(2\pi)^4} 
  \bell^2
  \notag \\
  &\quad\times
  \frac{1}{k_0-\ell_0 - \frac{\mu_I \cos \overline{\alpha}}{2} + \rmi \epsilon}
  \frac{1}{(\ell_0)^2 - c_s^2 \bell^2 + \rmi \epsilon} 
  \notag \\
  &= - \rmi \dfrac{\left( c_s g \right)^2}{2}
  \int \frac{\dd^3 \bell}{(2\pi)^3} 
  \bell^2
  \notag \\
  &\quad\times
  \frac{1}{k_0- c_s |\bell| - \frac{\mu_I \cos \overline{\alpha}}{2} + \rmi \epsilon}
  \frac{1}{c_s|\bell| - \rmi \epsilon},
\end{align}
where we performed the $\ell_0$ integration by closing the contour in the lower half-plane.
Using $\lim_{\epsilon\to+0} \frac{1}{x-\rmi\epsilon} = \mathrm{P} \frac{1}{x} + \rmi \pi\delta(x)$, we note that the real part is ultraviolet divergent and can be absorbed into local counterterms in the effective theory.\footnote{The real part of the regularized loop correction contributes to the proton on-shell energy.
This loop contribution is scheme dependent, and
a complete determination of the energy shift is beyond the scope of this paper.}
In contrast, the imaginary part is finite and reads
\begin{align}
\im\Sigma_p(k)
&= -\frac{g^2}{4\pi c_s^3}
\left(k_0-\frac{\mu_I\cos\overline{\alpha}}{2}\right)^3
\notag \\
&\quad\times
\theta\left(k_0-\frac{\mu_I\cos\overline{\alpha}}{2}\right).
\end{align}
Evaluating this on the proton pole $k_0=-\mu_I\cos\overline{\alpha}/2$,
we obtain the proton decay width in the pion superfluid as
\begin{equation}
 \begin{split}
  \Gamma_p 
  := -2 \im \Sigma_p 
  \left(k_0 = - \frac{\mu_I\cos\overline{\alpha}}{2} \right)
  = \frac{g_A^2}{8\pi f^2}
  \left( \dfrac{\delta}{c_s} \right)^3,
  \end{split}
  \label{eq:Gammap}
\end{equation}
where we introduced the static-energy splitting between proton and neutron in the superfluid phase as
\begin{equation}
 \delta 
 := \delta m_p - \delta m_n    
 = |\mu_I| \cos \overline{\alpha}
 = m^2_\pi/|\mu_I|.
 \label{eq:mp-mn}
\end{equation}

\begin{figure}[t]
  \centering
  \includegraphics[width=0.8\linewidth]{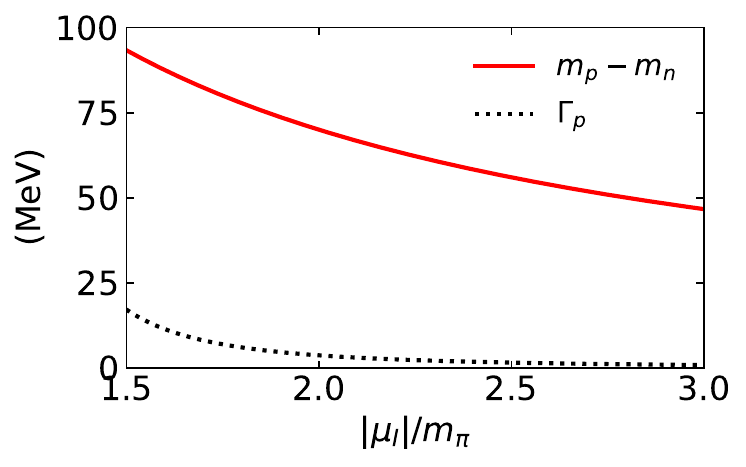}
  \caption{
    Proton decay width~\eqref{eq:Gammap} compared with 
    the static-energy splitting in the pion superfluid as functions of the normalized isospin chemical potential.
  }
  \label{fig:width-proton}
\end{figure}

The calculated width $\Gamma_p$ is shown in Fig.~\ref{fig:width-proton} as the black dotted line.
We use the values $g_A \simeq 1.27$, $f \simeq 92.4~\mathrm{MeV}$, and $m_\pi \simeq 140~\mathrm{MeV}$.
The decay width is much smaller than the proton--neutron static-energy gap, indicating that the proton is long-lived.
The different behaviors of the width and the gap originate from their different $|\mu_I|$ dependencies.
The width scales as $1/(|\mu_I|^3 c_s^3)$, including the $|\mu_I|$ dependence of the sound speed $c_s$, whereas the gap has a milder dependence, scaling as $1/|\mu_I|$.
A key to understanding this $\mu_I$ dependence is the energy and momentum carried by the emitted phonon.
The energy carried by the emitted phonon is equal to the proton--neutron energy gap $\delta$, corresponding to an on-shell momentum $|\bell|=\delta/c_s$.
The $p$-wave axial-vector vertices then contribute a factor of $|\bell|^2$ to the squared amplitude.
An additional factor of $|\bell|$ arises from the phase space of the emitted phonon together with the normalization from the phonon propagator.
These factors lead to the rapid decrease of the decay width.

Since the proton is a long-lived particle at $|\mu_I| \gtrsim 1.5 m_\pi$,
the approximation of treating it as a stable particle is well justified.
We neglect the proton decay width in the following sections.

\begin{figure}[t]
  \centering
  \includegraphics[width=7cm]{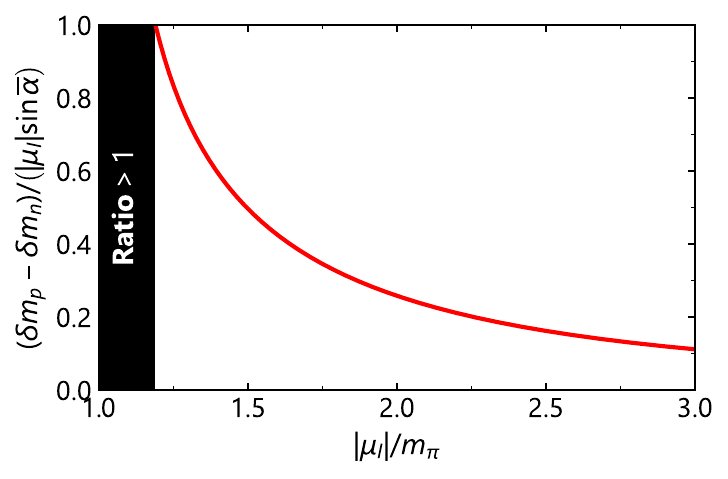}
  \caption{Ratio of the proton--neutron static-energy
  difference to the amplitude-mode mass.
  }
  \label{fig:ratio-gap-over-amp}
\end{figure}

Let us examine the validity of the phonon--nucleon EFT by comparing the amplitude-mode mass, which sets the hard scale of the present EFT,
with the proton--neutron static-energy gap, which is relevant for nucleon dynamics.
Figure~\ref{fig:ratio-gap-over-amp} shows the ratio of the gap to the amplitude-mode mass.
For $|\mu_I| \lesssim 1.2 m_\pi$, the ratio exceeds unity, so that one must explicitly take into account the amplitude mode to describe nucleon dynamics.
In contrast, for $|\mu_I|>1.5m_\pi$, the ratio falls below 0.5, indicating a reasonable separation between the two scales.
This separation becomes better as $|\mu_I|$ increases.
Therefore, the phonon--nucleon EFT obtained by integrating out the amplitude mode provides a reasonable description of low-energy proton dynamics in this region.
This region is also consistent with the long-lived proton picture.

\section{Neutron--neutron interaction}
\label{sec:nn-interaction}

In this section, we discuss the leading-order description of the two-body interactions between neutrons in a pion superfluid mediated by the superfluid phonons.
As shown in the previous section, the neutron is the lowest-energy baryon,
while the proton is a narrow resonance that can decay into a neutron by emitting a superfluid phonon.
It is therefore natural to expect that the intermediate proton plays an important role in the neutron--neutron ($nn$) potential, in analogy with the role of the $\Delta$ resonance in nuclear forces in the QCD vacuum.

With this motivation, we analyze the $nn$ interaction using two effective theories: the proton-full superfluid EFT of Eq.~\eqref{eq:Leff-nucleon-phonon}, which keeps the proton as an explicit degree of freedom, and a proton-less superfluid EFT obtained by integrating out the proton.
As we will see, both descriptions capture the same longest-range central force, namely a van der Waals-type tail.
We begin with the proton-less superfluid EFT in Sec.~\ref{sec:protonless} and then extend the discussion by including the proton explicitly in Sec.~\ref{sec:protonfull}.

\subsection{Proton-less two-phonon exchange potential}\label{sec:protonless}

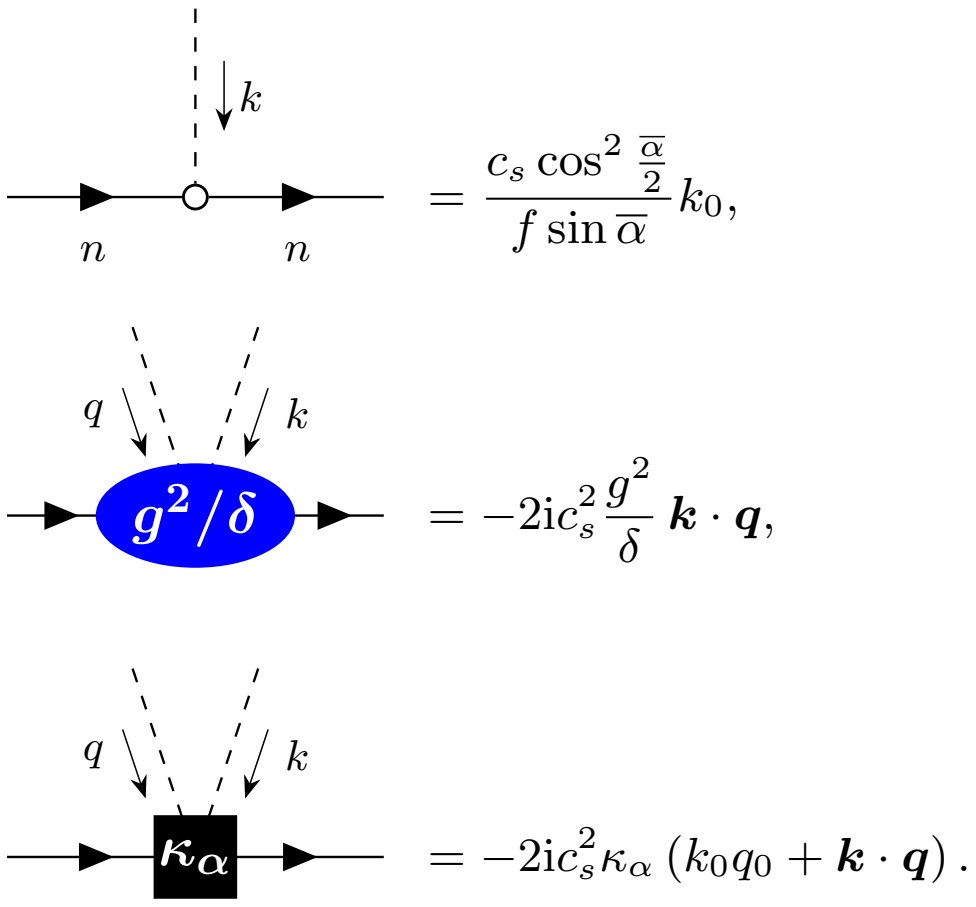
\begin{figure}[t]
    \centering
\begin{align*}
\scalebox{0.9}{
  \begin{tikzpicture}[baseline=(o.base)]
   \begin{feynhand}
    \vertex (o) at (0,-0.1) {};
    \vertex (f2) at (1.5,0) {};
    \vertex (f1) at (-1.5,0) {};
    \vertex [densityvertex] (v) at (0,0) {};
    \vertex (d) at (0,1.5) {};
    \node at (-0.75,-0.4) {$n$};
    \node at (0.75,-0.4) {$n$};
    \propag [fer] (f1) to (v);
    \propag [fer] (v) to (f2);
    \propag [sca, mom={[arrow shorten=0.3] $k$}] (d) to (v);
   \end{feynhand}
  \end{tikzpicture}}
&=
\frac{c_s \cos^2 \frac{\overline{\alpha}}{2}}{f\sin\overline{\alpha}}k_0,
\notag \\
\scalebox{0.9}{
  \begin{tikzpicture}[baseline=(o.base)]
   \begin{feynhand}
    \vertex (o) at (0,-0.1) {};
    \vertex (f2) at (1.5,0) {};
    \vertex (f1) at (-1.5,0) {};
    \vertex (v) at (0,0) {};
    \vertex (d1) at (0.5,1.5) {};
    \vertex (d2) at (-0.5,1.5) {};
    \node at (0.75,0.75) {$k$};
    \node at (-0.75,0.75) {$q$};
    \tikzset{
    ferleft/.style={
      draw=none,
      postaction={
        draw,
        line width=\feynhandlinesize,
        /tikzfeynhand/with arrow=0.30
      }
    },
    ferright/.style={
      draw=none,
      postaction={
        draw,
        line width=\feynhandlinesize,
        /tikzfeynhand/with arrow=0.70
      }
    }
    }
    \propag [ferleft] (f1) to (v);
    \propag [ferright] (v) to (f2);
    \propag [sca, mom={[arrow shorten=0.3]}] (d1) to (v);
    \propag [sca, mom'={[arrow shorten=0.3]}] (d2) to (v);
    \tikzset{
  gvertex/.style={
    ellipse,
    draw=blue,
    fill=blue,
    text=white,
    minimum width=1.45cm,
    minimum height=0.72cm,
    inner sep=1pt,
    font=\bfseries\boldmath\fontsize{13}{13}\selectfont
  }
  }
    \node[gvertex] at (v) {$g^2/\delta$};
   \end{feynhand}
  \end{tikzpicture}}
&=
-2\rmi c_s^2
\frac{g^2}{\delta}\,
\bk\cdot\bq ,
\notag\\[1.0em]
\scalebox{0.9}{
  \begin{tikzpicture}[baseline=(o.base)]
   \begin{feynhand}
    \vertex (o) at (0,-0.1) {};
    \vertex (f2) at (1.5,0) {};
    \vertex (f1) at (-1.5,0) {};
    \vertex (v) at (0,0) {};
    \vertex (d1) at (0.5,1.5) {};
    \vertex (d2) at (-0.5,1.5) {};
    \node at (0.75,0.75) {$k$};
    \node at (-0.75,0.75) {$q$};
    \propag [fer] (f1) to (v);
    \propag [fer] (v) to (f2);
    \propag [sca, mom={[arrow shorten=0.3]}] (d1) to (v);
    \propag [sca, mom'={[arrow shorten=0.3]}] (d2) to (v);
    \node[kappavertex] at (v) {$\kappa_\alpha$};
   \end{feynhand}
  \end{tikzpicture}}
&=
-2\rmi c_s^2\kappa_{\alpha}
\left(
 k_0 q_0+\bk\cdot\bq
\right).
\end{align*}
    \caption{Feynman rules for interaction vertices of the proton-less EFT.}
    \label{fig:Feynman-rule-proton-less}
\end{figure}

We discuss the leading long-range contribution to the neutron--neutron potential within the proton-less effective field theory.
To this end, we integrate out the proton from the original Lagrangian~\eqref{eq:Leff-nucleon-phonon} as
\begin{align}
    \int \Dcal{p^\dag} \Dcal{p}
    \exp\left[ \rmi \int_x \Lcal_{\eff} \right] \propto
    \exp\left[ \rmi \int_x \Lcal^{n\varphi}_{\eff} \right],
\end{align}
where the integral with the subscript $x$ denotes integration over spacetime.
Since the proton appears at most quadratically in the leading effective Lagrangian~\eqref{eq:Leff-nucleon-phonon}, the functional integral over the proton fields is Gaussian and can be performed straightforwardly.
For an external neutron with the on-shell energy $-\delta/2$, the proton propagator can be expanded at low energies as
\begin{align}
p^\dag \dfrac{1}{\rmi\partial_0-\delta/2} p
\approx
\dfrac{-1}{\delta} p^\dag p.
\end{align}
At leading order in the derivative expansion, the proton propagator is thus replaced by the inverse energy gap.
Applying this approximation to the original Lagrangian~\eqref{eq:Leff-nucleon-phonon}, we obtain the leading proton-less effective Lagrangian,
\begin{align}
\Lcal_{\eff}^{n\varphi}
&=
\frac{1}{2}
\left[
(\partial_0\varphi)^2
-c_s^2(\bnab\varphi)^2
\right]
+n^\dagger
\left(
\rmi\partial_0+\frac{\delta}{2}
\right)n
\notag \\
&\quad
+\frac{c_s\cos^2 \frac{\overline{\alpha}}{2}}{f\sin \overline{\alpha}}
n^\dagger n\,\partial_0\varphi
+\frac{c_s^2g^2}{\delta}
n^\dagger n\,(\bnab\varphi)^2
\notag \\
&\quad
+ c_s^2\kappa_{\alpha}
n^\dagger n
\left[
(\partial_0\varphi)^2
+(\bnab\varphi)^2
\right]
+\cdots,
\label{eq:protonless_lagrangian}
\end{align}
from which we can read off the Feynman rules for the leading interaction vertices of the proton-less EFT, as summarized in Fig.~\ref{fig:Feynman-rule-proton-less}.
Note that the factors of two in the two-phonon vertices arise from
the equivalent contractions of the two identical phonon fields.

Let us now derive the leading long-range contribution to the potential between static neutrons.
Although the interaction vertices in Fig.~\ref{fig:Feynman-rule-proton-less} give rise to one- and multi-phonon exchange diagrams, not all of them contribute to the static potential.
The one-phonon exchange contribution from the $n^\dagger n\,\partial_0\varphi$ vertex vanishes because there is no energy transfer between static neutrons.
More generally, this coupling does not contribute to the static neutron--neutron potential at any order of phonon exchange.

One simple trick to understand this fact is to perform a field redefinition.
In the static limit, where the neutron has no spatial kinetic term, the coupling can be eliminated by the field redefinition
\begin{align}
   n
   =
   \exp\left[ \rmi \,
   \dfrac{c_s \cos^2\frac{\overline{\alpha}}{2}}{f\sin{\overline{\alpha}}}
   \varphi
   \right] \,
   \widetilde{n}
   \label{eq:n-redefinition}
\end{align}
without modifying the other interaction terms.
Equivalently, for neutrons fixed in space, the coupling reduces to a total time derivative and does not affect the static interaction energy. 
We explicitly verify this result for two-phonon exchange in Appendix~\ref{app:Four-derivative}.

Therefore, the leading long-range contribution comes from
two-phonon exchange between the seagull vertices, as represented by
\begin{equation}
 - \rmi \tilV_{nn} (\bk) = 
 \scalebox{0.8}{
  \begin{tikzpicture}[baseline=(o.base)]
   \begin{feynhand}
    \vertex (o) at (0,-0.1) {};   
    \vertex (a) at (2,1) {};
    \vertex (b) at (2,-1) {};
    \vertex (v1) at (0,1) {};
    \vertex (c) at (-2,1) {};
    \vertex (d) at (-2,-1) {};
    \vertex (v2) at (0,-1) {};
    \vertex at (-0.7,1.3) {$n$}; 
    \vertex at (-0.7,-1.3) {$n$}; 
    \vertex at (0.7,1.3) {$n$}; 
    \vertex at (0.7,-1.3) {$n$};  
    \propag [with arrow=0.22, with arrow =0.78] (c) to (a);
    \propag [with arrow=0.22, with arrow =0.78] (d) to (b);
    \propag [sca, mom={[arrow shorten=0.3] $\frac{k}{2}+\ell$}] (v2) to [out=180,in=180, looseness=1] (v1);
    \propag [sca, revmom={[arrow shorten=0.3] $\frac{k}{2}-\ell$}] (v1) to [out=0,in=0, looseness=1] (v2);
    \node[seagullvertex] at (v1) {};
    \node[seagullvertex] at (v2) {}; 
  \end{feynhand}
 \end{tikzpicture}}.
\end{equation}
There are two types of seagull vertices.
The vertex generated from the axial-vector coupling by integrating out the proton is enhanced as $|\mu_I|$ increases because the proton--neutron mass gap becomes smaller.
The vertex induced by integrating out $\delta\alpha$ is instead suppressed at larger $|\mu_I|$ because the phase--amplitude mixing becomes weaker in the non-dilute Bose--Einstein condensation (BEC) regime and the mass of $\delta\alpha$ increases proportionally to $|\mu_I|$.
The ratio of the two coupling constants is
\begin{align}
    \dfrac{ \kappa_\alpha }{ g^2/\delta }
    =
    \dfrac{ 2 }{ g_A^2 \sin^2{\overline{\alpha}} } \left( \dfrac{m_\pi}{\mu_I} \right)^4.
\end{align}
The ratio sharply decreases from $0.3$ at $|\mu_I|=1.5m_\pi$ to $0.08$ at $|\mu_I|=2.0m_\pi$.
Therefore, the $g^2/\delta$ vertex gives the dominant contribution for sufficiently large $|\mu_I|$.

\begin{figure*}[t]
  \centering
  \includegraphics[width= 0.9\linewidth]{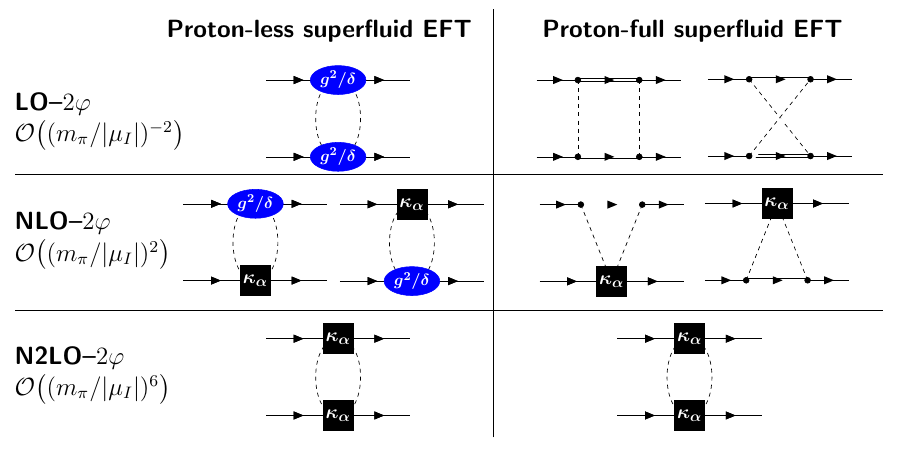}
 \caption{
    Hierarchy of the two-phonon exchange potentials between neutrons in the expansion in $m_\pi/|\mu_I|$ within the proton-less and proton-full superfluid EFTs.
    The couplings are those appearing in Eq.~\eqref{eq:protonless_lagrangian}.
    The blue ellipses denote the axial-vector coupling squared divided by the proton--neutron static-energy gap.
    The black box represents the vertex generated by integrating out
    the amplitude mode $\delta\alpha$.
    The right column represents the proton-full case, for which the hierarchy is valid at large distances, $y=\delta r/c_s \gg 1$.
 }
\label{fig:hierarchy-nn}
\end{figure*}

This allows us to organize the two-phonon exchange diagrams according to which vertices they contain, as summarized in Fig.~\ref{fig:hierarchy-nn}.
At lowest order (LO), the contribution labeled LO-$2\varphi$ involves two $g^2/\delta$ vertices.
The next-to-leading-order (NLO-$2\varphi$) and next-to-next-to-leading-order
(N2LO-$2\varphi$) contributions contain one and two $\kappa_\alpha$ vertices, respectively.

The proton-less two-phonon exchange $nn$ potential can then be written as
\begin{align}
 V^{\mathrm{less}}_{nn}(\br)
 =
 V^{\mathrm{LO}}_{2\varphi}(\br)
 +
 V^{\mathrm{NLO}}_{2\varphi}(\br)
 +
 V^{\mathrm{N2LO}}_{2\varphi}(\br).
 \label{eq:V-total-pless}
\end{align}
The detailed procedure for deriving each contribution is presented in Appendix~\ref{app:pot-two-phonon-exch}.
We evaluate the potential in the coordinate space, focusing on $r>0$.
The UV divergences give rise to contact terms localized at $r=0$ and therefore do not affect the finite-range potential.
The contributions at each order are given by
\begin{align}
 V^{\mathrm{LO}}_{2\varphi}(\br) 
 &=
 - \left(\frac{g^2}{\delta}\right)^2
 \frac{43 c_s}{32 \pi^3 |\br|^7},
 \label{eq:Vnn-gA-pless}
 \\
 V^{\mathrm{NLO}}_{2\varphi}(\br)
 &= 
 - \, \frac{g^2}{\delta}\,\kappa_\alpha \,
 \frac{(43-7c_s^2)c_s}{16\pi^3 |\br|^7},
 \label{eq:Vnn-mixed-pless}
 \\
 V^{\mathrm{N2LO}}_{2\varphi}(\br)
 &=
 - \, \kappa_\alpha^2  \,
 \frac{(43 - 14c_s^2 + 3c_s^4 )c_s}{32 \pi^3 |\br|^7}.
 \label{eq:V-N2LO-pless}
\end{align}
Since $c_s^2 < 1$ and $\kappa_\alpha > 0$ for $|\mu_I|>m_\pi$, all three contributions are always negative.
Remarkably, all contributions have a van der Waals-type tail proportional to $-1/r^7$, similar to the phonon-mediated potential between heavy impurities in cold atomic superfluids~\cite{Fujii:2022bua}.

\begin{figure}[t]
    \centering
    \includegraphics[width=7cm]{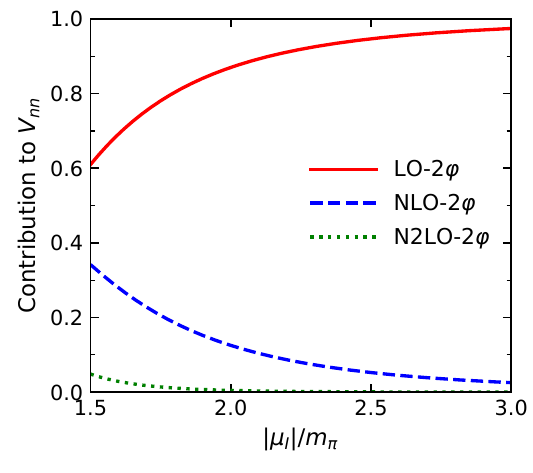}
    \caption{
    Ratios of the LO, NLO, and N2LO contributions to the total $nn$ potential in the proton-less EFT.
    The three contributions are shown by the solid, dashed, and dotted lines, respectively.
    }
    \label{fig:ratio-contribution-pless}
\end{figure}

Figure~\ref{fig:ratio-contribution-pless} shows the relative contribution of each order to the total $nn$ potential~\eqref{eq:V-total-pless}.
The hierarchy among the contributions is clearly observed over the range $|\mu_I|>1.5m_\pi$ considered here.
Around $|\mu_I|\simeq1.5m_\pi$, the NLO potential gives a moderate contribution.
The N2LO contribution remains small throughout the entire range, reaching a maximum of $5\%$ at $|\mu_I|=1.5m_\pi$.

\subsection{Proton-full two-phonon exchange potential}
\label{sec:protonfull}

Next, we investigate the two-phonon exchange potential with the proton kept as an explicit degree of freedom, which allows us to study a wider range of distances.
There are three types of contributions, as shown in the right column of Fig.~\ref{fig:hierarchy-nn}.
These correspond to resolving the axial-vector-induced vertices in the proton-less diagrams by introducing the proton as an explicit degree of freedom.

The two-phonon exchange diagrams in the proton-full EFT follow the same hierarchy as in the proton-less EFT at large distances, $y=\delta r/c_s\gg1$.
As in the proton-less case, the seagull vertices induced by integrating out the amplitude mode are suppressed at larger $|\mu_I|$.
The box-type diagrams give the leading-order contribution.
The triangle-type diagrams, containing one seagull vertex induced by integrating out the massive amplitude mode $\delta\alpha$, give the next-to-leading-order contribution.
The football-type diagram is identical to the N2LO diagram in the proton-less superfluid EFT.

We now present the proton-full two-phonon exchange potentials (see Appendix~\ref{app:pot-two-phonon-exch} for the detailed derivation).
By performing a Wick rotation from real to imaginary frequency, $\ell_0\to\rmi\xi$, followed by a Fourier transformation to coordinate space, we can express the two-phonon exchange potential in terms of Green tensors as
\begin{align}
 V_{2\varphi}(\br)
 &= \int \dfrac{\dd^3 \bk}{(2\pi)^3} \rme^{\rmi \bk \cdot\br}
 \tilV_{2\varphi}(\bk)
\notag \\
  &= -\dfrac{1}{\pi} \int^{\infty}_{-\infty}\dd\xi\,
  \alpha^{(1)}_{\mu\nu}(\rmi\xi)
  \alpha^{(2)}_{\rho\sigma}(-\rmi\xi)
 \notag \\
 &\hspace{52pt} \times
  \Gcal_{\mu\rho}(\rmi\xi,-\br)
  \Gcal_{\nu\sigma}(\rmi\xi,\br),
 \label{eq:Vnn_tensor}
\end{align}
where the relativistic dipole Green tensor $\Gcal$ is defined as
\begin{align}
  \Gcal_{\mu\nu}(\rmi\xi,\br)
  = \int \frac{\dd^3 \bell}{(2\pi)^3}
     \frac{\ell^{\rm E}_\mu\ell^{\rm E}_\nu\,\rme^{\rmi \bell\cdot\br}}
          {\xi^2+c_s^2\bell^2},
\end{align}
with $\ell^{\rm E}_\mu=(\xi,\bell)$.
Note that all contractions are taken with the Euclidean metric.

The tensors $\alpha_{\mu\nu}^{(p)}$ ($p=1,2$) play a role analogous to the electromagnetic polarizability tensors of neutral atoms and molecules,\footnote{A corresponding formulation for two-photon exchange interactions was developed by Feinberg and Sucher~\cite{Feinberg:1970zz}, with related approaches discussed in studies of Casimir--Polder interactions in atomic and molecular physics~\cite{Safari2006,Buhmann:2006waj}.} so we refer to them as polarizability tensors.
In the present case, they describe the effective coupling of each neutron to two superfluid phonons, including contributions from local seagull interactions and intermediate proton propagation.
As shown in Appendix~\ref{app:pot-two-phonon-exch}, they are given by 
\begin{widetext}
\begin{align}
 \alpha_{\mu\nu}^{(p)}(\rmi\xi)
 &=
 c_s^2
 \Bigg[
 \frac{g^2}{\xi^2+\delta^2}
 \left(
 \delta\sum_{i=1}^{3}\delta_{\mu i}\delta_{\nu i}
 -\xi\sum_{i,j,m=1}^{3}
 \epsilon_{ijm} \sigma^{(p)}_m
 \delta_{\mu i}\delta_{\nu j}
 \right)
 -\kappa_\alpha
 \left(
 \delta_{\mu0}\delta_{\nu0}
 -\sum_{i=1}^{3}\delta_{\mu i}\delta_{\nu i}
 \right)
 \Bigg],
 \label{eq:alpha-proton-full}
\end{align}
\end{widetext}
where $\sigma^{(p)}_m$ denotes the $m$th Pauli matrix acting on the spin of neutron $p$.

The polarizability tensor thus consists of a spin-independent symmetric part and a spin-dependent antisymmetric part.
While the symmetric part gives rise to the central interaction, the antisymmetric part generates spin-spin and tensor interactions between neutrons.

Substituting the polarizability tensors into Eq.~\eqref{eq:Vnn_tensor}, we obtain the neutron--neutron potential in the proton-full superfluid EFT.
The resulting potential can be decomposed into central, spin-spin, and tensor force components as
\begin{align}
V_{nn}^{\mathrm{full}}(\br)
={}&
V_C(r)
+V_S(r)\,
\bsigma^{(1)}\cdot\bsigma^{(2)}
+V_T(r)\,S_{12}(\rhat),
\label{eq:V-total-pfull}
\end{align}
where $\rhat:=\br/r$ and $S_{12}$ denotes the tensor operator,
\begin{equation}
S_{12}(\rhat)
 :=
3(\bsigma^{(1)}\cdot\rhat)
(\bsigma^{(2)}\cdot\rhat)
-\bsigma^{(1)}\cdot\bsigma^{(2)}.
\end{equation}
The three components are given by
\begin{align}
V_C(r)
=&
V_C^{\mathrm{box}}(r)
+V_C^{\mathrm{tri}}(r)
+V_C^{\mathrm{fb}}(r)
\notag\\
=&
-\frac{g^4 c_s}{8\pi^3\delta^2 r^7}
\mathcal C(y)
-\frac{g^2}{\delta}\kappa_\alpha
\frac{c_s}{4\pi^3r^7}
\mathcal T(y)
\notag\\
&+V_{2\varphi}^{\mathrm{N2LO}}(r),
\label{eq:V-central-pfull}
\\
V_S(r)
=&
-\frac{g^4 c_s}{8\pi^3\delta^2r^7}
\mathcal S_\sigma(y),
\label{eq:V-spin-pfull}
\\
V_T(r)
=&
-\frac{g^4 c_s}{8\pi^3\delta^2r^7}
\mathcal S_T(y),
\label{eq:V-tensor-pfull}
\end{align}
with $y:=\delta r/c_s$.
As shown in Fig.~\ref{fig:hierarchy-nn},
the three terms in $V_C(r)$ correspond to
the box, triangle, and football contributions,
respectively.
The spin-spin and tensor interactions arise
solely from the box diagrams.

The dimensionless functions are given by
the integral representations
\begin{subequations}
\begin{align}
\mathcal C(y)
&=
\int_0^\infty \dd x\,
\rme^{-2x}
\frac{y^4}{(x^2+y^2)^2}
P_C(x),
\\
\mathcal S_\sigma(y)
&=
\int_0^\infty \dd x\,
\rme^{-2x}
\frac{y^2}{(x^2+y^2)^2}
P_S(x),
\\
\mathcal S_T(y)
&=
\int_0^\infty \dd x\,
\rme^{-2x}
\frac{y^2}{(x^2+y^2)^2}
P_T(x),
\\
\mathcal T(y)
&=
\int_0^\infty \dd x\,
\rme^{-2x}
\frac{y^2}{x^2+y^2}
\notag\\
&\quad\times
\left[
P_C(x)-c_s^2x^2(x+1)^2
\right],
\end{align}
\end{subequations}
where the polynomials are defined as
\begin{subequations}
\begin{align}
P_C(x)
&=x^4+4x^3+10x^2+12x+6,
\\
P_S(x)
&=\frac{2}{3}x^2(x+1)
(2x^2+3x+3),
\\
P_T(x)
&=-\frac{2}{3}x^2(x+1)
(x^2+3x+3).
\end{align}
\label{eq:pcpspt}
\end{subequations}

The expressions above determine the neutron--neutron potential at finite distances within the validity range of the EFT.
Before examining its finite-distance behavior, let us first consider the large-distance limit $y=\delta r/c_s\gg1$. 
In this limit, the dimensionless functions behave as
\begin{align}
\mathcal C(y)
&\sim\frac{43}{4},
\notag\\
\mathcal T(y)
&\sim\frac{43-7c_s^2}{4},
\notag\\
\mathcal S_\sigma(y)
&\sim\frac{7}{y^2},
\notag\\
\mathcal S_T(y)
&\sim-\frac{21}{4y^2}.
\end{align}
The asymptotic forms of $\mathcal C(y)$ and $\mathcal T(y)$ show that the central potential has a $-1/r^7$ tail that agrees with the proton-less result.
Specifically, the box and triangle contributions approach $V_{2\varphi}^{\mathrm{LO}}$ and $V_{2\varphi}^{\mathrm{NLO}}$, respectively, while the football contribution is identical to $V_{2\varphi}^{\mathrm{N2LO}}$ at all distances.

The asymptotic forms of $\mathcal S_\sigma(y)$ and $\mathcal S_T(y)$ show that the spin-spin and tensor interactions decay as $1/r^9$, in contrast to the $-1/r^7$ central interaction.
This additional suppression can be understood from the polarizability tensor in Eq.~\eqref{eq:alpha-proton-full}.
At low frequencies $\xi\ll\delta$, the antisymmetric part of the polarizability tensor is suppressed by a factor of $\xi/\delta$ relative to the symmetric contribution from intermediate proton propagation.
Since the spin-dependent interactions arise from
the product of two antisymmetric parts, they acquire a suppression factor of order $(\xi/\delta)^2$.
The characteristic frequency $\xi\sim c_s/r$ then leads to a relative suppression of order $(c_s/\delta r)^2$ at large distances.
As $|\mu_I|$ increases, the proton--neutron energy gap $\delta$ decreases, shifting the asymptotic regime $y\gg1$ to larger distances.
The spin-dependent interactions may therefore remain significant at intermediate distances.

\begin{figure}[t]
  \centering
  \includegraphics[width=8 cm]{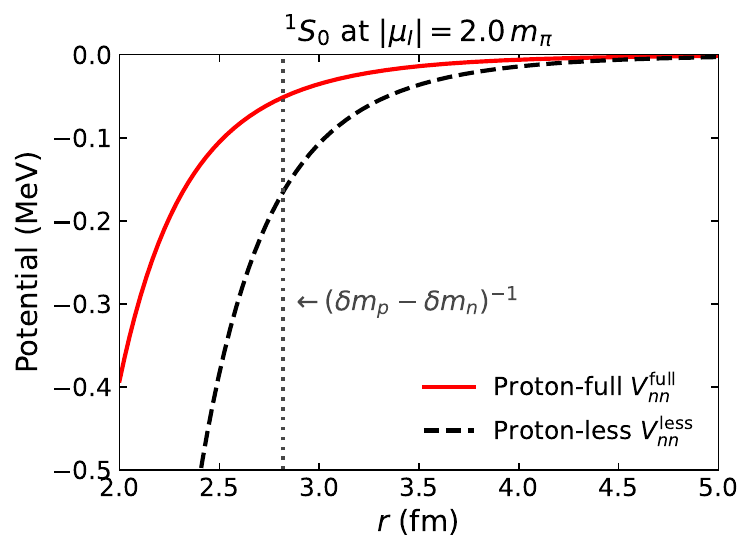}
 \caption{
    Neutron--neutron potentials as functions of the neutron separation in the ${}^1S_0$ channel at $|\mu_I|=2.0m_\pi$.
    The solid and dashed lines represent the proton-full and proton-less potentials, respectively.
    As a reference, the inverse proton--neutron static-energy gap is shown by the vertical dotted line.
 }
\label{fig:pot_protonfull_less_comp}
\end{figure}

We now examine how the proton-full and proton-less
potentials differ away from the long-distance limit.
Figure~\ref{fig:pot_protonfull_less_comp} compares the two potentials in the ${}^1S_0$ channel at $|\mu_I|=2.0m_\pi$.
The proton-full potential is less attractive than the proton-less result.
This difference reflects the frequency dependence of the intermediate proton propagator, which is neglected in the proton-less EFT through the static approximation $\rmi/(\rmi\xi-\delta)\to-\rmi/\delta$.
The two potentials become close at distances around $4.0~\fm$, as expected from the large-distance limit discussed above.
For reference, the inverse proton--neutron gap is $\delta^{-1} = 2.8~\fm$ at $|\mu_I|=2.0m_\pi$, as indicated in Fig.~\ref{fig:pot_protonfull_less_comp}.
This value is close to the characteristic length scale $c_s/\delta\simeq2.5~\fm$ governing the large-distance expansion.

\begin{figure}[t]
  \centering
  \includegraphics[width=8 cm]{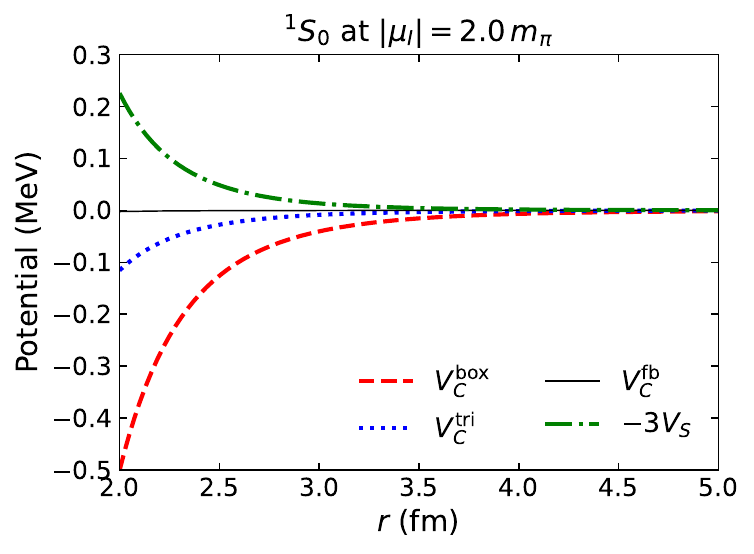}
 \caption{
    Different contributions to the proton-full neutron--neutron potential in the ${}^1S_0$ channel at     $|\mu_I|=2.0m_\pi$. 
    The dashed, dotted, and solid lines correspond to the central contributions from the box, triangle, and football diagrams, respectively.
    The dash-dotted line represents the spin-spin contribution $-3V_S(r)$, with the tensor contribution vanishing in this channel.
 }
\label{fig:pot_protonfull_decomposition}
\end{figure}

Figure~\ref{fig:pot_protonfull_decomposition} shows the individual contributions to the proton-full potential in the ${}^1S_0$ channel at $|\mu_I|=2.0m_\pi$.
The central potential receives contributions from the box, triangle, and football diagrams, following the hierarchy illustrated in the right column of Fig.~\ref{fig:hierarchy-nn}.
The spin-spin contribution, which enters as $-3V_S(r)$ in this channel, is also significant at intermediate distances.
Thus, it can play an important role in the quantitative description of the potential.

The range of validity of the derived proton-full potential can be estimated from the mass of the amplitude mode, which sets the hard scale of the proton-full superfluid EFT.
At $|\mu_I|=2.0m_\pi$, the amplitude-mode mass is $|\mu_I|\sin\overline{\alpha}=1.9m_\pi$.
The corresponding length scale is $(1.9m_\pi)^{-1}=0.7~\fm$, suggesting that the derived potential is applicable at distances $r\gg0.7~\fm$.

The unresolved short-distance physics is encoded in nucleon--nucleon contact interactions, which are not included in the present analysis.
To assess the impact of the van der Waals-type tail on observables such as scattering phase shifts, one needs to introduce appropriate contact terms at a given cutoff.
The resulting irreducible potential can then be used to solve the Lippmann--Schwinger equation, following the standard Weinberg EFT framework~\cite{Weinberg:1991um}.
Such a calculation would facilitate comparisons with future lattice-QCD results; we leave this for future work.

\section{Summary and Outlook}\label{sec:summary}

We have constructed a superfluid effective field theory describing nucleons interacting with superfluid phonons in a pion superfluid at finite isospin chemical potential.
Starting from the leading-order chiral Lagrangian with heavy nucleon fields,
we derived the phonon--nucleon interactions, including an axial-vector vertex
and a seagull-type vertex induced by integrating out a massive amplitude mode.
For negative isospin chemical potential, the neutron becomes the lightest baryon,
while the proton becomes an unstable resonance that can decay into a neutron by emitting a phonon.
For $ -\mu_I \gtrsim 1.5m_\pi$, the proton decay width is much smaller
than the proton--neutron static-energy gap.
This energy hierarchy justifies treating the proton as a long-lived excitation.

Based on this separation of energy scales, we have established a hierarchy of EFTs, as summarized in Fig.~\ref{fig:EFThierarchy}.
The proton-full superfluid EFT retains both nucleons and superfluid phonons as explicit degrees of freedom, whereas the proton-less superfluid EFT is obtained by integrating out the proton
and is valid at energies well below the proton--neutron static-energy gap.
We have also established a hierarchy of the two-phonon exchange potentials
in terms of the typical ratio $m_\pi/|\mu_I|$ based on the scaling of the vertices.
The resulting hierarchy of contributions from
lowest order to next-to-next-to-leading order is illustrated in Fig.~\ref{fig:hierarchy-nn}.

Using the proton-less superfluid EFT, we derived an attractive neutron--neutron potential with a van der Waals-type (or Casimir--Polder-type tail) proportional to $-1/r^7$ at large distances.
We then evaluated the potential in the proton-full superfluid EFT, retaining the frequency dependence of the intermediate proton propagator.
The proton-full potential reproduces the proton-less result in the long-distance limit, but appreciable deviations arise at intermediate distances due to the relatively small proton--neutron static-energy gap.
The proton-full superfluid EFT also reveals spin-spin and tensor interactions, which decay as $1/r^9$ at large distances, in contrast to the $-1/r^7$ central interaction.
At intermediate distances, however, the spin-spin contribution can play an important role in the quantitative behavior of the neutron--neutron potential.

The present study motivates several directions for future research.
A natural extension of the present framework is to incorporate the full baryon octet.
This would allow us to investigate the excitation properties of hyperons and their phonon-mediated interactions in a pion superfluid.
Such an analysis will be presented in a forthcoming work~\cite{Jinno:inprep}.
Another interesting direction is to investigate neutron--neutron interactions in a pion superfluid directly from lattice QCD.
Recent developments in lattice methods for hadron--hadron interactions at finite chemical potential~\cite{Murakami:2023ejc} provide a possible starting point for such studies.
A comparison with the present EFT predictions would help clarify how pion condensation modifies baryonic interactions, particularly their long-range behavior.

Beyond the two-neutron interaction studied here, an important direction is to investigate the role of phonon-mediated interactions in baryonic many-body systems.
At finite baryon density, such interactions may influence the properties of pion-condensed baryonic matter, with possible implications for neutron-star interiors.
At higher isospin densities, the weak-coupling description of QCD~\cite{Son:2000xc} predicts quark--antiquark Cooper pairing, while quark--meson models~\cite{Kojo:2024sca,Chiba:2024cny} suggest a crossover from pion Bose--Einstein condensation to this pairing regime.
Exploring the evolution of baryonic excitations and their interactions across these regimes would extend the present analysis toward a broader understanding of many-body physics of dense QCD.

\acknowledgments

The authors thank Yoshimasa Hidaka, Toru Kojo, Tetsuo Hyodo,
Shuhei Minato, Noriyuki Sogabe, Martin Mojahed, Nora Brambilla, Mark Alford, and Sanjay Reddy for stimulating discussion and helpful comments.
M.H. is supported by the Japan Society for the Promotion of Science (JSPS) KAKENHI Grants No. 23K25870, No. 25K01002, No. 25K07316, and No. 26H01407.
A.J. was supported in part by the Grants-in-Aid
for Scientific Research from JSPS (Grant No. JP25KJ1584).
This work was partially supported by the COREnet project of RCNP at The University of Osaka, the RIKEN iTHEMS, and the Niigata University Quantum Research Center (NU-Q).

\section*{AI use disclosure}
The authors used GPT-6.2 Astra and Claude Fable 5.1
to clarify theoretical arguments and assist with manuscript preparation.
The authors critically evaluated and revised all generated material
and take full responsibility for the content of the manuscript.

\bibliographystyle{utphys}
\bibliography{refs}

\pagebreak
\widetext
\appendix

\section{Explicit verification of vanishing two-phonon exchange contributions including the $n^\dagger n\partial_0\varphi$ vertex}
\label{app:Four-derivative}

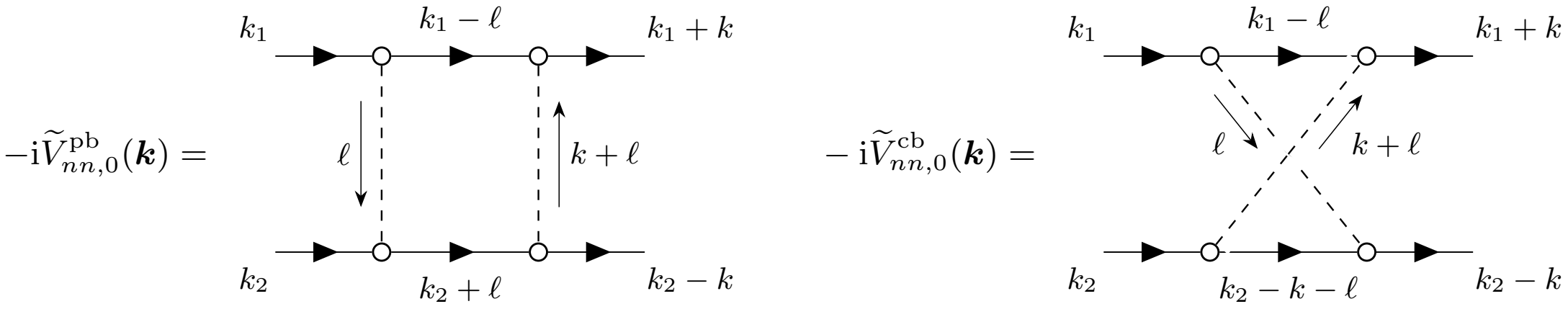
\begin{figure}[b]
 \centering
 \begin{align*}
 -\rmi \tilV_{nn,0}^{\mathrm{pb}}(\bk)
 =
 \scalebox{0.9}{
 \begin{tikzpicture}[baseline=(o.base)]
  \begin{feynhand}
   \vertex (o) at (0,-0.1) {};
   \vertex (a) at (-2,1) {};
   \vertex (b) at (-2,-1) {};
   \vertex (c) at (2,1) {};
   \vertex (d) at (2,-1) {};
   \vertex [densityvertex] (v1) at (-0.8,1) {};
   \vertex [densityvertex] (v2) at (-0.8,-1) {};
   \vertex [densityvertex] (v3) at (0.8,1) {};
   \vertex [densityvertex] (v4) at (0.8,-1) {};
   % External and intermediate neutron lines
   \propag [with arrow=0.5] (a)  to (v1);
   \propag [with arrow=0.5] (v1) to (v3);
   \propag [with arrow=0.5] (v3) to (c);
   \propag [with arrow=0.5] (b)  to (v2);
   \propag [with arrow=0.5] (v2) to (v4);
   \propag [with arrow=0.5] (v4) to (d);
   % Phonon lines
   \propag [sca, mom'={$\ell$}] (v1) to (v2);
   \propag [sca, revmom={$k+\ell$}] (v3) to (v4);
   % Momentum labels
   \node [font=\small] at (-2.1,1.28) {$k_1$};
   \node [font=\small] at (-2.1,-1.28) {$k_2$};
   \node [font=\small] at (2.35,1.28) {$k_1+k$};
   \node [font=\small] at (2.35,-1.28) {$k_2-k$};
   \node [font=\small] at (0,1.38)
     {$k_1-\ell$};
   \node [font=\small] at (0,-1.38)
     {$k_2+\ell$};
  \end{feynhand}
 \end{tikzpicture}}
 \qquad 
 -\rmi \tilV_{nn,0}^{\mathrm{cb}}(\bk)
 =
 \scalebox{0.9}{
 \begin{tikzpicture}[baseline=(o.base)]
  \begin{feynhand}
   \coordinate (x) at (0,0) {};
   \vertex (a) at (-2,1) {};
   \vertex (b) at (-2,-1) {};
   \vertex (c) at (2,1) {};
   \vertex (d) at (2,-1) {};
   \vertex [densityvertex] (v1) at (-0.8,1) {};
   \vertex [densityvertex] (v2) at (-0.8,-1) {};
   \vertex [densityvertex] (v3) at (0.8,1) {};
   \vertex [densityvertex] (v4) at (0.8,-1) {};
   % External and intermediate neutron lines
   \propag [with arrow=0.5] (a)  to (v1);
   \propag [with arrow=0.5] (v1) to (v3);
   \propag [with arrow=0.5] (v3) to (c);
   \propag [with arrow=0.5] (b)  to (v2);
   \propag [with arrow=0.5] (v2) to (v4);
   \propag [with arrow=0.5] (v4) to (d);
   % Crossed phonon lines
   \propag [sca, mom'={$\ell$}] (v1) to (x);
   \propag [sca] (x) to (v4);
   \propag [sca, top] (v2) to (x);
   \propag [sca, mom'={$k+\ell$}, top] (x) to (v3);
   % Momentum labels
   \node [font=\small] at (-2.1,1.28) {$k_1$};
   \node [font=\small] at (-2.1,-1.28) {$k_2$};
   \node [font=\small] at (2.35,1.28) {$k_1+k$};
   \node [font=\small] at (2.35,-1.28) {$k_2-k$};
   \node [font=\small] at (0,1.38)
     {$k_1 - \ell$};
   \node [font=\small] at (0,-1.38)
     {$k_2 - k - \ell$};
  \end{feynhand}
 \end{tikzpicture}}
 \end{align*}
 \caption{
 Two-phonon exchange $nn$ potentials
 generated by the vertex involving $n^\dag n \, \partial_0 \varphi$.
 All solid lines, including the intermediate lines, denote neutrons.
 The external energies satisfy $k_{1,0}=k_{2,0}=-\delta/2$ and $k_0=0$.
 The open circles denote the $n^\dagger n \, \partial_0\varphi$ vertices.
 }
 \label{fig:nn-density-boxes}
\end{figure}

Here, we verify explicitly that the two-phonon exchange diagrams
involving $n^\dag n \, \partial_0\varphi$ vertices vanish.
First, let us consider the planar-box and crossed-box contributions with four $n^\dag n \, \partial_0\varphi$ vertices.
With the momentum assignment shown in Fig.~\ref{fig:nn-density-boxes}, they are given as
\begin{subequations}
\begin{align}
\tilV_{nn,0}^{\rm pb}(\bk)
={}&
- \left(\frac{c_s \cos^2 \frac{\overline{\alpha}}{2}}{f \sin
\overline{\alpha}}\right)^4
\int
\frac{\dd\ell_0}{2\pi \rmi}
\frac{\dd^3 \bell}{(2\pi)^3}
\frac{(\ell_0)^4}
{\left[(\ell_0)^2-c_s^2\omega_1^2+\rmi\epsilon\right]
\left[(\ell_0)^2-c_s^2\omega_2^2+\rmi\epsilon\right]}
\frac{1}{-\ell_0-\rmi\epsilon}
\frac{1}{\ell_0-\rmi\epsilon},
\\
\tilV_{nn,0}^{\rm cb}(\bk)
={}&
-\left(\frac{c_s \cos^2 \frac{\overline{\alpha}}{2}}{f \sin
\overline{\alpha}}\right)^4
\int
\frac{\dd\ell_0}{2\pi \rmi}
\frac{\dd^3 \bell}{(2\pi)^3}
\frac{(\ell_0)^4}
{\left[(\ell_0)^2-c_s^2\omega_1^2+\rmi\epsilon\right]
\left[(\ell_0)^2-c_s^2\omega_2^2+\rmi\epsilon\right]}
\frac{1}{\ell_0-\rmi\epsilon}
\frac{1}{\ell_0-\rmi\epsilon}.
\end{align}
\label{eq:Vnn0}
\end{subequations}
Regarding the $\ell_0$ integral, the phonon propagators yield poles at
$\ell_0 = \pm c_s\omega_1 \mp \rmi \epsilon$ and $\ell_0 = \pm c_s\omega_2 \mp \rmi \epsilon$.
For these poles, the $\ell_0$ contour can be closed in the lower half-plane.
However, these poles have no influence on the sum of the two potentials,
since the rest of the $\ell_0$ dependence is exactly opposite in sign
between the two diagrams in the $\epsilon\to 0$ limit,
which can be taken safely in this case.

The nucleon propagators have poles at $\ell_0 = \pm\rmi\epsilon$ in the planar-box diagram
and a double pole at $\ell_0 = \rmi\epsilon$ in the crossed-box diagram.
In the limit $\epsilon\to 0$, the two poles of the planar box create the so-called pinch singularity~\cite{Weinberg:1991um}, so this limit has to be taken carefully.
Na\"ively, the poles approach $\ell_0 \to 0$ and
give no contribution when combined with the numerator factor $(\ell_0)^4$.
One can show this explicitly by taking the limit $\epsilon\to 0$ carefully.
The nucleon-propagator part of the sum of the two potentials reads
\begin{align}
\frac{1}{\ell_0-\rmi\epsilon}\left(\frac{1}{-\ell_0-\rmi\epsilon}+\frac{1}{\ell_0-\rmi\epsilon}\right)
=\frac{2\pi \rmi\,\delta_\epsilon(\ell_0)}{\ell_0-\rmi\epsilon},
\quad
\delta_\epsilon(x)
:= \frac{1}{\pi}\frac{\epsilon}{x^2+\epsilon^2},
\end{align}
where $\delta_\epsilon(x)$ converges weakly to $\delta(x)$ as $\epsilon\to 0$.
Combined with the numerator factor $(\ell_0)^4$,
the absolute value of the integrand is bounded for any $\epsilon>0$ as
\begin{align}
\left|\frac{(\ell_0)^4}{\ell_0-\rmi\epsilon}\,\delta_\epsilon(\ell_0)\right|
=\frac{\epsilon}{\pi}\frac{(\ell_0)^4}{[(\ell_0)^2+\epsilon^2]^{3/2}}
\le\frac{\epsilon}{\pi}\,|\ell_0|.
\end{align}
Since the phonon propagators decay as $(\ell_0)^{-4}$ at large $|\ell_0|$, the $\ell_0$ integral away from the phonon poles is of $O(\epsilon)$ and vanishes in the limit $\epsilon\to 0$.

Thus, the planar-box and crossed-box contributions cancel out exactly as
\begin{align}
  \tilV_{nn,0}^{\rm pb}(\bk) + \tilV_{nn,0}^{\rm cb}(\bk) = 0.
\end{align}

\begin{figure}[h]
\centering
\begin{tabular}{ccc}
\scalebox{0.80}{
\begin{tikzpicture}
  \begin{feynhand}
    \vertex (a) at (-2,1) {};
    \vertex (b) at (2,1) {};
    \vertex (c) at (-2,-1) {};
    \vertex (d) at (2,-1) {};
    \vertex (v1) at (-0.8,1);
    \vertex (v2) at (0.8,1);
    \vertex (v3) at (0,-1);

    \propag [with arrow=0.5] (a) to (v1);
    \propag [with arrow=0.5, top] (v1) to (v2);
    \propag [with arrow=0.5] (v2) to (b);
    \propag [with arrow=0.22, with arrow=0.78] (c) to (d);
    \propag [sca] (v1) to (v3);
    \propag [sca] (v3) to (v2);

    \node[densityvertex] at (v1) {};
    \node[densityvertex] at (v2) {};
    \node[kappavertex] at (v3) {$\kappa_\alpha$};
  \end{feynhand}
\end{tikzpicture}}
\scalebox{0.85}{
\begin{tikzpicture}
  \begin{feynhand}
    \vertex (a) at (-2,1) {};
    \vertex (b) at (-2,-1) {};
    \vertex (c) at (2,1) {};
    \vertex (d) at (2,-1) {};
    \vertex (v1) at (-0.8,1) {};
    \vertex (v2) at (-0.8,-1) {};
    \vertex (v3) at (0.8,1) {};
    \vertex (v4) at (0.8,-1) {};

    \propag [with arrow=0.5] (a) to (v1);
    \propag [with arrow=0.5] (v1) to (v3);
    \propag [with arrow=0.5] (v3) to (c);
    \propag [with arrow=0.5] (b) to (v2);
    \propag [double, double distance=1.5pt, with arrow=0.5] (v2) to (v4);
    \propag [with arrow=0.5] (v4) to (d);

    \propag [sca] (v1) to (v2);
    \propag [sca] (v3) to (v4);

    \node[densityvertex] at (v1) {};
    \vertex[dot] at (v2) {};
    \node[densityvertex] at (v3) {};
    \vertex[dot] at (v4) {};
  \end{feynhand}
\end{tikzpicture}}
&
\scalebox{0.85}{
\begin{tikzpicture}
  \begin{feynhand}
    \vertex (a) at (-2,1) {};
    \vertex (b) at (-2,-1) {};
    \vertex (c) at (2,1) {};
    \vertex (d) at (2,-1) {};
    \vertex (v1) at (-0.8,1) {};
    \vertex (v2) at (-0.8,-1) {};
    \vertex (v3) at (0.8,1) {};
    \vertex (v4) at (0.8,-1) {};

    \propag [with arrow=0.5] (a) to (v1);
    \propag [double, double distance=1.5pt, with arrow=0.5] (v1) to (v3);
    \propag [with arrow=0.5] (v3) to (c);
    \propag [with arrow=0.5] (b) to (v2);
    \propag [with arrow=0.5] (v2) to (v4);
    \propag [with arrow=0.5] (v4) to (d);

    \propag [sca] (v1) to (v2);
    \propag [sca] (v3) to (v4);

    \vertex[dot] at (v1) {};
    \node[densityvertex] at (v2) {};
    \vertex[dot] at (v3) {};
    \node[densityvertex] at (v4) {};
  \end{feynhand}
\end{tikzpicture}}
\\ \\
\scalebox{0.8}{
\begin{tikzpicture}
  \begin{feynhand}
    \vertex (a) at (-2,1) {};
    \vertex (b) at (2,1) {};
    \vertex (c) at (-2,-1) {};
    \vertex (d) at (2,-1) {};
    \vertex (v1) at (-0.8,-1);
    \vertex (v2) at (0.8,-1);
    \vertex (v3) at (0,1);

    \propag [with arrow=0.5] (c) to (v1);
    \propag [with arrow=0.5] (v1) to (v2);
    \propag [with arrow=0.5] (v2) to (d);
    \propag [with arrow=0.22, with arrow=0.78] (a) to (b);
    \propag [sca] (v3) to (v1);
    \propag [sca] (v2) to (v3);

    \node[densityvertex] at (v1) {};
    \node[densityvertex] at (v2) {};
    \node[kappavertex] at (v3) {$\kappa_\alpha$};
  \end{feynhand}
\end{tikzpicture}}
\scalebox{0.85}{
\begin{tikzpicture}
  \begin{feynhand}
    \coordinate (x) at (0,0) {};
    \vertex (a) at (-2,1) {};
    \vertex (b) at (-2,-1) {};
    \vertex (c) at (2,1) {};
    \vertex (d) at (2,-1) {};
    \vertex (v1) at (-0.8,1) {};
    \vertex (v2) at (-0.8,-1) {};
    \vertex (v3) at (0.8,1) {};
    \vertex (v4) at (0.8,-1) {};

    \propag [with arrow=0.5] (a) to (v1);
    \propag [with arrow=0.5] (v1) to (v3);
    \propag [with arrow=0.5] (v3) to (c);
    \propag [with arrow=0.5] (b) to (v2);
    \propag [double, double distance=1.5pt, with arrow=0.5] (v2) to (v4);
    \propag [with arrow=0.5] (v4) to (d);

    \propag [sca] (v1) to (x);
    \propag [sca] (x) to (v4);
    \propag [sca, top] (v2) to (x);
    \propag [sca, top] (x) to (v3);

    \node[densityvertex] at (v1) {};
    \vertex[dot] at (v2) {};
    \node[densityvertex] at (v3) {};
    \vertex[dot] at (v4) {};
  \end{feynhand}
\end{tikzpicture}}
&
\scalebox{0.85}{
\begin{tikzpicture}
  \begin{feynhand}
    \coordinate (x) at (0,0) {};
    \vertex (a) at (-2,1) {};
    \vertex (b) at (-2,-1) {};
    \vertex (c) at (2,1) {};
    \vertex (d) at (2,-1) {};
    \vertex (v1) at (-0.8,1) {};
    \vertex (v2) at (-0.8,-1) {};
    \vertex (v3) at (0.8,1) {};
    \vertex (v4) at (0.8,-1) {};

    \propag [with arrow=0.5] (a) to (v1);
    \propag [double, double distance=1.5pt, with arrow=0.5] (v1) to (v3);
    \propag [with arrow=0.5] (v3) to (c);
    \propag [with arrow=0.5] (b) to (v2);
    \propag [with arrow=0.5] (v2) to (v4);
    \propag [with arrow=0.5] (v4) to (d);

    \propag [sca] (v1) to (x);
    \propag [sca] (x) to (v4);
    \propag [sca, top] (v2) to (x);
    \propag [sca, top] (x) to (v3);

    \vertex[dot] at (v1) {};
    \node[densityvertex] at (v2) {};
    \vertex[dot] at (v3) {};
    \node[densityvertex] at (v4) {};
  \end{feynhand}
\end{tikzpicture}}
\end{tabular}
    \caption{Diagrams with two $n^\dagger n \, \partial_0\varphi$ vertices.
The two diagrams in the left column contain a $\kappa_\alpha$ seagull vertex,
while the diagrams in the middle and right columns contain two axial-vector vertices.
The sum in each column vanishes.
}
\label{fig:diagrams-two-partial0}
\end{figure}
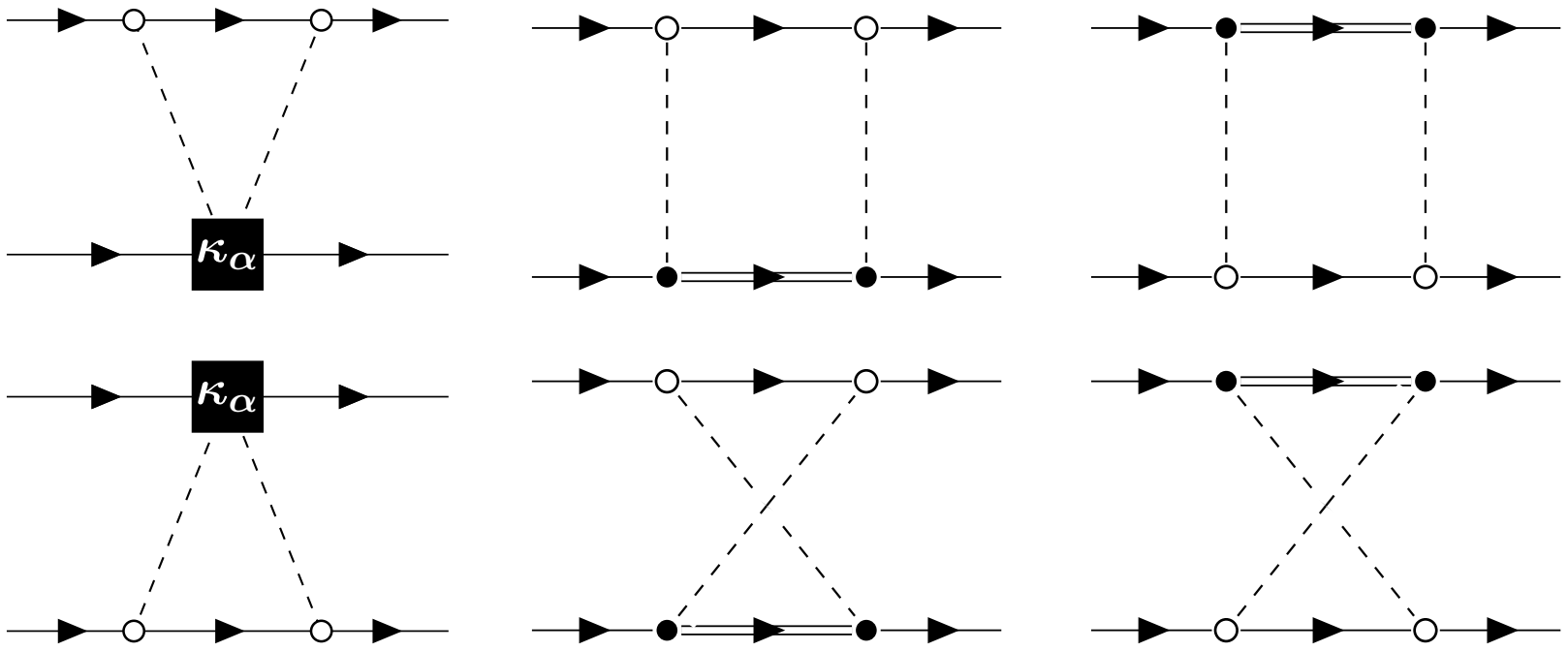

One can show the cancellation of the remaining two-phonon exchange diagrams
for each column in Fig.~\ref{fig:diagrams-two-partial0}.
Thus, as inferred from the field redefinition~\eqref{eq:n-redefinition},
the two-phonon exchange diagrams with $n^\dag n \, \partial_0\varphi$
vertices do not contribute.

\section{Derivation of two-phonon exchange potentials}
\label{app:pot-two-phonon-exch}

In this Appendix, we evaluate explicitly the two-phonon exchange diagrams in
Fig.~\ref{fig:hierarchy-nn} within proton-full superfluid EFT,
including the box, triangle, and football contributions.
Throughout this Appendix, we use the notation for the phonon momenta
\begin{equation}
\bomega_1:=\bell,\quad \bomega_2:=\bell+\bk,\quad
\omega_1:=|\bomega_1|,\quad \omega_2:=|\bomega_2|.
\end{equation}

All diagrams can be derived in the same way using the following tensor representation.
We first sketch the derivation,
then give the detailed calculations in the following subsections.
The two-phonon exchange potentials in momentum space are generally expressed as
\begin{align}
    \tilV(\bk)
    =
    \int \dfrac{\dd \ell_0}{2\pi\rmi} \dfrac{\dd^3 \bell}{(2\pi)^3}
    \dfrac{\rmi}{(\ell_0)^2 - c_s^2 \omega_1^2 + \rmi\epsilon}
    \dfrac{\rmi}{(\ell_0)^2 - c_s^2 \omega_2^2 + \rmi\epsilon}
    N((\ell_0)^2,\sigma^{(1)},\sigma^{(2)},\bomega_1,\bomega_2).
\end{align}
The first two factors represent the phonon propagators.
The factor $N$ collects the vertices and, when present, the intermediate-proton propagator.
Since the proton mass gap is positive, all singularities regarding the $\ell_0$ integral
lie outside the region swept by the contour during the Wick rotation $\ell_0\to \rmi \xi$,
allowing one to rewrite the potential as
\begin{align}
    \tilV(\bk)
    =
    \int \dfrac{\dd \xi}{2\pi} \dfrac{\dd^3 \bell}{(2\pi)^3}
    \dfrac{-\rmi}{\xi^2 + c_s^2 \omega_1^2}
    \dfrac{-\rmi}{\xi^2 + c_s^2 \omega_2^2}
    N((\rmi\xi)^2,\sigma^{(1)},\sigma^{(2)},\bomega_1,\bomega_2).
\end{align}

By applying the Fourier transformation
$V(\br) = \int \frac{\dd^3 \bk}{(2\pi)^3}
\rme^{\rmi \bk\cdot\br}\tilV(\bk)$,
using the factorization
$\rme^{\rmi \bk\cdot\br}
 = \rme^{-\rmi \bomega_1\cdot\br}
   \rme^{\rmi \bomega_2\cdot\br}$,
and converting the integral variable as
$\dd^3 \bell \dd^3 \bk = \dd^3 \bomega_1 \dd^3 \bomega_2$,
the momentum space integrals separate as
\begin{align}
    V(\br)
    = -\frac{1}{\pi}\int_{0}^{\infty}\dd\xi
    \int\frac{\dd^3 \bomega_1}{(2\pi)^3}\frac{\dd^3 \bomega_2}{(2\pi)^3}
    \dfrac{\rme^{-\rmi \bomega_1\cdot\br}}{\xi^2+c_s^2\omega_1^2}
    \dfrac{\rme^{\rmi \bomega_2\cdot\br}}{\xi^2+c_s^2\omega_2^2}
    N((\rmi\xi)^2,\sigma^{(1)},\sigma^{(2)},\bomega_1,\bomega_2),
  \label{eq:Vnn-r-general}
\end{align}
where only the even part of the integrand in $\xi$ contributes.
According to the Feynman rules in Fig.~\ref{fig:Feynman-rule-2-flavor},
each phonon insertion to the nucleon line creates one momentum from the derivative vertex.
Since there are four phonon insertions on the nucleon lines,
the numerator of $N$ contains a product of four momentum factors.
By introducing $(\omega_1)_\mu=(\xi,\bomega_1)$ and $(\omega_2)_\mu=(\xi,\bomega_2)$
with Euclidean index $\mu$, one can write down the factor $N$ as
\begin{align}
    N
    =
    2\, \alpha^{(1)}_{\mu\nu}(\rmi\xi,\sigma^{(1)}) \alpha^{(2)}_{\rho\sigma}(-\rmi\xi,\sigma^{(2)})
    \, \omega_{1\mu}\, \omega_{1\rho}\, \omega_{2\nu}\, \omega_{2\sigma},
    \label{eq:factor-N-decomp}
\end{align}
where the so-called polarizability tensor $\alpha^{(n)}$
encodes the response of the intermediate state to the phonon insertions.
We define the Euclidean vector $\ell^{\rm E}_\mu:=(\xi,\bell)$ and the relativistic version of the dipole Green tensor
\begin{align}
  \Gcal_{\mu\nu}(\rmi \xi,\br)
  := \int \frac{\dd^3 \bell}{(2\pi)^3}
     \frac{\ell^{\rm E}_\mu\ell^{\rm E}_\nu\,\rme^{\rmi \bell\cdot\br}}
          {\xi^2+c_s^2\bell^2}
  =
    \begin{pmatrix}
      S & -\rmi H_i/c_s \\
      -\rmi H_i/c_s & G_{ij}/c_s^2
    \end{pmatrix},
  \label{eq:Green-tensor-def}
\end{align}
where, for $x := \xi r / c_s >0$,
\begin{subequations}\label{eq:fblines}
\begin{align}
  S(\rmi \xi,\br)
  &:=
  \int \frac{\dd^3 \bell}{(2\pi)^3}
  \frac{ \xi^2 \rme^{\rmi \bell\cdot\br}}{\xi^2+c_s^2\bell^2}
  = \frac{\rme^{-x}}{4\pi r^3}\, x^2 ,
  \label{eq:G00-S}\\
  H_i(\rmi \xi,\br)
  &:=
  \rmi c_s \int \frac{\dd^3 \bell}{(2\pi)^3}
  \frac{ \xi \ell_i \rme^{\rmi \bell\cdot\br}}{\xi^2+c_s^2\bell^2}
  = -\frac{\rme^{-x}}{4\pi r^3}\, x(x+1)\,\hat{r}_i ,
  \label{eq:G0i-H}\\
  G_{ij}(\rmi \xi,\br)
  &:=
  c_s^2\int \frac{\dd^3 \bell}{(2\pi)^3}
  \frac{ \ell_i \ell_j \rme^{\rmi \bell\cdot\br}}{\xi^2+c_s^2\bell^2}
  = \frac{\rme^{-x}}{4\pi r^3}
    \left[\delta_{ij}(1+x) - \hat{r}_i\hat{r}_j(x^2+3x+3)\right].
  \label{eq:Gij}
\end{align}
\end{subequations}
Equations~\eqref{eq:factor-N-decomp} and~\eqref{eq:Green-tensor-def}
give the useful master form as
\begin{align}
    V(\br)
    =
    -\dfrac{2}{\pi} \int^{\infty}_{0}\dd\xi\,
    \alpha^{(1)}_{\mu\nu}(\rmi\xi) \alpha^{(2)}_{\rho\sigma}(-\rmi\xi)
    \Gcal_{\mu\rho}(\rmi\xi,-\br)
    \Gcal_{\nu\sigma}(\rmi\xi,\br).
    \label{eq:V-master-form}
\end{align}
The remaining task performed in the following subsections
is to determine the form of $\alpha$ for each diagram and evaluate the imaginary-frequency integral analytically whenever possible, and numerically otherwise.

\subsection{Box diagrams}\label{sec:diagram-box}

\begin{figure}[b]
 \centering
\begin{gather*}
  - \rmi \tilV_{nn}^{\mathrm{pb}} (\bk)
  = \scalebox{0.95}{
  \begin{tikzpicture}[baseline=(o.base)]
   \begin{feynhand}
   \vertex (o) at (0,-0.1) {};   
   \vertex (c) at (2,1) {};
   \vertex (d) at (2,-1) {};
   \vertex (v1) at (-0.8,1);
   \vertex (v2) at (-0.8,-1);
   \vertex (v3) at (0.8,1);
   \vertex (v4) at (0.8,-1);
   \vertex (a) at (-2,1) {};
   \vertex  (b) at (-2,-1) {};   
   \vertex [font=\small] at (-2.1,1) {$k_1$}; 
   \vertex [font=\small]at (-2.1,-1) {$k_2$}; 
   \vertex [font=\small] at (2.4,1) {$k_1+k$}; 
   \vertex [font=\small] at (2.4,-1) {$k_2-k$}; 
   \vertex [font=\small] at (0,1.4) {$k_1-\ell$}; 
   \vertex [font=\small] at (0,-1.4) {$k_2+\ell$}; 
   \node [font=\small] at (-0.9,1.4) {$\sigma^{(1)}_i$};
   \node [font=\small] at (0.9,1.4) {$\sigma^{(1)}_j$};
   \node [font=\small] at (-0.9,-1.4) {$\sigma^{(2)}_{i'}$};
   \node [font=\small] at (0.9,-1.4) {$\sigma^{(2)}_{j'}$};
   \propag [with arrow=0.5] (a) to (v1);
   \propag [double, double distance=1.5pt, with arrow=0.5] (v1) to (v3);
   \propag [with arrow=0.5] (v3) to (c);
   \propag [with arrow=0.5] (b) to (v2);
   \propag [double, double distance=1.5pt, with arrow=0.5] (v2) to (v4);
   \propag [with arrow=0.5] (v4) to (d);
   \propag [sca, mom'={[arrow shorten=0.4] $\ell$}] (v1) to (v2);
   \propag [sca, revmom={[arrow shorten=0.4] $k+\ell$}] (v3) to (v4);
   \vertex [dot] at (-0.8,1) {}; 
   \vertex [dot] at (-0.8,-1) {}; 
   \vertex [dot] at (0.8,1) {}; 
   \vertex [dot] at (0.8,-1) {}; 
   \end{feynhand}
  \end{tikzpicture}}
  \qquad
  - \rmi \tilV_{nn}^{\mathrm{cb}} (\bk)
  =
  \scalebox{0.95}{
  \begin{tikzpicture}[baseline=(o.base)]
   \begin{feynhand}
   \vertex (o) at (0,-0.1) {};   
   \vertex (o1) at (0,0);   
   \vertex (c) at (2,1) {};
   \vertex (d) at (2,-1) {};
   \vertex (v1) at (-0.8,1);
   \vertex (v2) at (-0.8,-1);
   \vertex (v3) at (0.8,1);
   \vertex (v4) at (0.8,-1);
   \vertex (a) at (-2,1) {};
   \vertex (b) at (-2,-1) {};   
   \vertex [font=\small] at (-2.1,1) {$k_1$}; 
   \vertex [font=\small] at (-2.1,-1) {$k_2$}; 
   \vertex [font=\small] at (2.4,1) {$k_1+k$}; 
   \vertex [font=\small] at (2.4,-1) {$k_2-k$}; 
   \vertex [font=\small] at (0,1.4) {$k_1-\ell$}; 
   \vertex [font=\small] at (0,-1.4) {$k_2-k-\ell$}; 
   \node [font=\small] at (-1,1.4) {$\sigma^{(1)}_i$};
   \node [font=\small] at (1.1,1.4) {$\sigma^{(1)}_j$};
   \node [font=\small] at (-1,-1.4) {$\sigma^{(2)}_{i'}$};
   \node [font=\small] at (1.1,-1.4) {$\sigma^{(2)}_{j'}$};
   \propag [with arrow=0.5] (a) to (v1);
   \propag [with arrow=0.5] (v3) to (c);
   \propag [with arrow=0.5] (b) to (v2);
   \propag [with arrow=0.5] (v4) to (d);
   \propag [sca, mom'={[arrow shorten=0.33] $\ell$}] (v1) to (o1);
   \propag [sca] (o1) to (v4);
   \propag [sca, top] (v2) to (o1);
   \propag [sca, mom'={[arrow shorten=0.33] $\ell+k$}, top] (o1) to (v3);
   \propag [double, double distance=1.5pt, with arrow=0.5, top] (v1) to (v3);
   \propag [double, double distance=1.5pt, with arrow=0.5, top] (v2) to (v4);
   \vertex [dot] at (-0.8,1) {}; 
   \vertex [dot] at (-0.8,-1) {}; 
   \vertex [dot] at (0.8,1) {}; 
   \vertex [dot] at (0.8,-1) {}; 
   \end{feynhand}
  \end{tikzpicture}}
 \end{gather*}
 \caption{
    Planar-box (left) and crossed-box (right) diagrams contributing to
    the long-range $nn$ interaction in the superfluid phase
    within proton-full superfluid EFT.
    The external neutron energies are
    $k_{1,0}=k_{2,0}= - \delta/2$, and the static energy transfer is $k_0=0$.
}
 \label{fig:planar-crossed-boxes}
\end{figure}
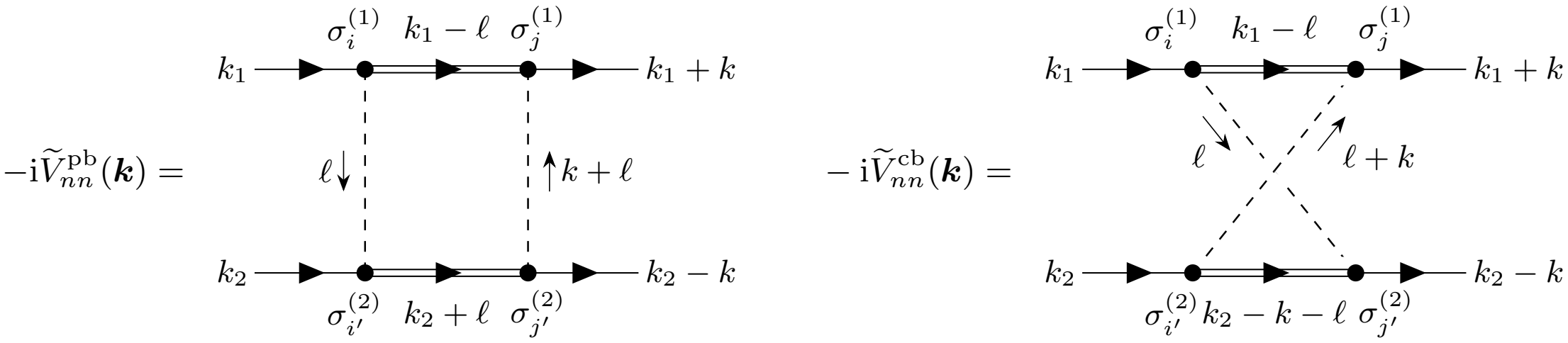

There are two contributions from the box diagrams for the two-phonon exchange potential
as shown in Fig.~\ref{fig:planar-crossed-boxes}.
Applying the Feynman rules in Fig.~\ref{fig:Feynman-rule-2-flavor} and
setting the external neutrons to be on-shell and static,
the planar-box and crossed-box potentials are represented as
\begin{subequations}
\begin{align}
\tilV_{nn}^{\mathrm{pb}}(\bk) &= -c_s^4 g^4\int\frac{\dd\ell_0}{2\pi\rmi}\frac{\dd^3 \bell}{(2\pi)^3}
\frac{\rmi}{(\ell_0)^2-c_s^2\omega_1^2+\rmi\epsilon}
\frac{\rmi}{(\ell_0)^2-c_s^2\omega_2^2+\rmi\epsilon}
\frac{\rmi}{-\ell_0+\delta_1-\rmi\epsilon}
\frac{\rmi}{\ell_0+\delta_2-\rmi\epsilon}
\Npb,
\\
\tilV_{nn}^{\mathrm{cb}}(\bk) &= -c_s^4 g^4\int\frac{\dd\ell_0}{2\pi\rmi}\frac{\dd^3 \bell}{(2\pi)^3}
\frac{\rmi}{(\ell_0)^2-c_s^2\omega_1^2+\rmi\epsilon}
\frac{\rmi}{(\ell_0)^2-c_s^2\omega_2^2+\rmi\epsilon}
\frac{\rmi}{\ell_0+\delta_1-\rmi\epsilon}
\frac{\rmi}{\ell_0+\delta_2-\rmi\epsilon}
\Ncb.
\end{align}
\end{subequations}
In the present work, we set $\delta_1=\delta_2=\delta=m_p-m_n=m_\pi^2/|\mu_I|$.
Although only the equal-gap case is used in this work,
we here present the formulas for generally different gaps $\delta_1$ and $\delta_2$
for future applications to systems with unequal gaps, such as hyperon systems.

The factors $\Npb$ and $\Ncb$ are represented as
\begin{align}
\Npb
&=\sigma^{(2)}_{j'}(k_{j'}+\ell_{j'})\sigma^{(2)}_{i'}\ell_{i'}
\sigma^{(1)}_j(k_j+\ell_j)\sigma^{(1)}_i\ell_i
\notag \\
&:=\left[P-\rmi\bm A\cdot\bsigma^{(2)}\right]
\left[P-\rmi\bm A\cdot\bsigma^{(1)}\right],
\\
\Ncb
&=\sigma^{(2)}_{j'}\ell_{j'}\sigma^{(2)}_{i'}(k_{i'}+\ell_{i'})
\sigma^{(1)}_j(k_j+\ell_j)\sigma^{(1)}_i\ell_i
\notag \\
&:=\left[P+\rmi\bm A\cdot\bsigma^{(2)}\right]
\left[P-\rmi\bm A\cdot\bsigma^{(1)}\right],
\end{align}
with $P:=\bell\cdot(\bell+\bk)$ and $\bm A:=\bell\times\bk=\bomega_1\times\bomega_2$.
Wick rotation, $\ell_0 \to \rmi\xi$, gives
\begin{subequations}
\begin{align}
  \tilV_{nn}^{\mathrm{pb}} (\bk) 
  &= -c_s^4 g^4
  \int \frac{\dd^3 \bell}{(2\pi)^3}
  \Npb \Dpb
  ,\\
  \tilV_{nn}^{\mathrm{cb}} (\bk) 
  &= -c_s^4 g^4
  \int \frac{\dd^3 \bell}{(2\pi)^3}
  \Ncb \Dcb,
\end{align}
\end{subequations}
where the propagators with the integral over the imaginary frequency are summarized as
\begin{align}
	\Dpb
	&= \int \dfrac{\dd\xi}{2\pi}
	\frac{1}{\xi^2 + c_s^2 \omega_1^2}
	\frac{1}{\xi^2 + c_s^2 \omega_2^2}
	\frac{1}{-\rmi\xi + \delta_1}
    \frac{1}{\rmi\xi + \delta_2},
	\\
	\Dcb
	&=\int \dfrac{\dd\xi}{2\pi}
	\frac{1}{\xi^2 + c_s^2 \omega_1^2}
	\frac{1}{\xi^2 + c_s^2 \omega_2^2}
	\frac{1}{\rmi\xi + \delta_1}
    \frac{1}{\rmi\xi + \delta_2}.
\end{align}
Since terms linear in $\bm A=\bell\times\bk$ vanish upon azimuthal integration,
the factors $\Npb$ and $\Ncb$ reduce to, by keeping the surviving terms,
\begin{equation}
\Npb\to P^2-(\bm A\cdot\bsigma^{(2)})(\bm A\cdot\bsigma^{(1)}),\qquad \Ncb\to P^2+(\bm A\cdot\bsigma^{(2)})(\bm A\cdot\bsigma^{(1)}).
\end{equation}
The total box contribution therefore takes the compact form
\begin{align}
\tilV^{\mathrm{box}}_{nn}(\bk)&:=\tilV_{nn}^{\mathrm{pb}}(\bk)+\tilV_{nn}^{\mathrm{cb}}(\bk)
\notag \\
&=-c_s^4g^4\int\frac{\dd^3 \bell}{(2\pi)^3}
\Big[P^2(\Dpb+\Dcb)-(\bm A\cdot\bsigma^{(2)})(\bm A\cdot\bsigma^{(1)})(\Dpb-\Dcb)\Big].
\end{align}
Since linear dependence of $\xi$ in the numerator vanishes
after the $\xi$ integration,
the remaining terms in the nucleon propagators
in the coefficient $(\Dpb \pm \Dcb)$ are reduced to
\begin{align}
 \hbox{planar box:}&\quad \frac{1}{-\rmi\xi+\delta_1}\frac{1}{\rmi\xi+\delta_2}
 \to
 \frac{\delta_1 \delta_2 + \xi^2}{(\xi^2 + (\delta_1)^2)(\xi^2 + (\delta_2)^2)},
 \\
 \hbox{crossed box:}&\quad \frac{1}{\rmi \xi + \delta_1}\frac{1}{\rmi \xi + \delta_2}
 \to
 \frac{\delta_1 \delta_2 - \xi^2}{(\xi^2 + (\delta_1)^2)(\xi^2 + (\delta_2)^2)}.
\end{align}
After the Fourier transform, the potential becomes
\begin{align}
    V^{\mathrm{box}}_{nn}(\br)
    =-c_s^4g^4 \dfrac{2}{\pi} \int^\infty_0\dd\xi \,
    \frac{\dd^3 \bomega_1}{(2\pi)^3} \frac{\dd^3 \bomega_2}{(2\pi)^3} \,
    \frac{\rme^{-\rmi \bomega_1\cdot\br} \rme^{\rmi \bomega_2\cdot\br}}{(\xi^2+c_s^2\omega_1^2)(\xi^2+c_s^2\omega_2^2)}
    \frac{ \delta_1 \delta_2 P^2 - \xi^2 (\bm A\cdot\bsigma^{(2)})(\bm A\cdot\bsigma^{(1)}) }{(\xi^2 + (\delta_1)^2)(\xi^2 + (\delta_2)^2)}.
    \label{eq:V-box-before-master}
\end{align}

Let us rewrite the potential~\eqref{eq:V-box-before-master} in the useful master form~\eqref{eq:V-master-form}.
The appropriate polarizability tensor is determined as
\begin{align}
 \alpha^{(p)}_{\mu 0}(\rmi\xi) &= \alpha^{(p)}_{0\mu}(\rmi\xi) = 0, \qquad
 \alpha^{(p)}_{ij}(\rmi\xi)
 = c_s^2\frac{(g_p)^2}{\xi^2 + (\delta_p)^2}
 \left(\delta_p \,\delta_{ij}-\xi\,\epsilon_{ijm}\sigma^{(p)}_m\right),
\end{align}
where the particle index runs $p=1,2$, and we have also allowed for different coupling constants $g_1$ and $g_2$ for generality.
Combined with the dipole Green tensor~\eqref{eq:Green-tensor-def},
substitution into the master form gives
\begin{align}
V_{nn}^{\mathrm{box}}(\br)
&=-\frac{2(g_1g_2)^2}{\pi}\int_0^\infty \dd\xi\,
\frac{\delta_1\delta_2G_{ij}G_{ij}
-\xi^2\epsilon_{ijm}\epsilon_{kln}G_{ik}G_{jl}
\sigma^{(1)}_m\sigma^{(2)}_n}
{(\xi^2+(\delta_1)^2)(\xi^2+(\delta_2)^2)}.
\end{align}
Contracting the remaining tensors gives
\begin{align}
V_{nn}^{\mathrm{box}}(\br)
&=
-\frac{(g_1g_2)^2 c_s}
{8\pi^3\delta_1\delta_2 r^7}
\int_0^\infty \dd x\,
\frac{y_1y_2\,\rme^{-2x}}
{(x^2+y_1^2)(x^2+y_2^2)}
\Big[
y_1y_2P_C(x)
+P_S(x)\,
 \bsigma^{(1)}\cdot\bsigma^{(2)}
+P_T(x)\,S_{12}(\rhat)
\Big],
\label{eq:Vnn_pful_intform}
\end{align}
where the coefficient polynomials $P_C$, $P_S$, and $P_T$
are defined in Eq.~\eqref{eq:pcpspt},
$x=\xi r/c_s$, and $y_p=\delta_p r/c_s$.
The weight of the central part arises from $G_{ij}G_{ij}
=[\rme^{-x}/(4\pi r^3)]^2P_C(x)$, and the spin and tensor parts
from the
$\epsilon_{ijm}\epsilon_{kln}G_{ik}G_{jl}$ contraction.

Let us derive the asymptotic form for the case $\delta_1=\delta_2$.
The longest-range part at $y=\delta r/c_s \gg 1$ lies in the central part.
With the help of the asymptotic expansion
\begin{equation}
\int_0^\infty \dd x\,\frac{\rme^{-2x}y^4P_C(x)}{(x^2+y^2)^2}
= \int_0^\infty \dd x\,\left[1+\Ocal(y^{-2})\right]\rme^{-2x}P_C(x)
= \frac{43}{4}+\Ocal(y^{-2}),
\end{equation}
the asymptotic form is obtained as
\begin{align}
 \Vnn(r)
 \to -\frac{43g^4c_s}{32\pi^3\delta^2r^7}
 = -\frac{43g_A^4\mu_I^2c_s}{512\pi^3f^4m_\pi^4r^7}.
\end{align}
This form is exactly the same as the leading-order proton-less potential~\eqref{eq:Vnn-gA-pless}.

\subsection{Triangle diagrams}\label{sec:V-triangle}

\begin{figure*}[b]
\centering
\begin{equation}
-\rmi\tilV^{\mathrm{tri1}}_{nn}(\bk) =
\scalebox{0.95}{
 \begin{tikzpicture}[baseline=(o.base)]
  \begin{feynhand}
   \vertex (o) at (0,-0.1) {};
   \vertex (a) at (-2,1) {};
   \vertex (b) at (2,1) {};
   \vertex (c) at (-2,-1) {};
   \vertex (d) at (2,-1) {};
   \vertex (v1) at (-0.8,1);
   \vertex (v2) at (0.8,1);
   \vertex (v3) at (0,-1);
   \vertex [font=\small] at (-2.1,1) {$k_1$}; 
   \vertex [font=\small] at (-2.1,-1) {$k_2$}; 
   \vertex [font=\small] at (2.4,1) {$k_1+k$}; 
   \vertex [font=\small] at (2.4,-1) {$k_2-k$}; 
   \vertex [font=\small] at (0.0,1.4) {$-\ell+k_1$}; 
   \node [font=\small] at (-1.0,1.4) {$\sigma^{(1)}_i$};
   \node [font=\small] at (1.0,1.4) {$\sigma^{(1)}_j$};
   \propag [with arrow=0.5] (a) to (v1);
   \propag [double, double distance=1.5pt, with arrow=0.5, top] (v1) to (v2);
   \propag [with arrow=0.5] (v2) to (b);
   \propag [with arrow=0.22, with arrow=0.78] (c) to (d);
   \propag [sca, mom'={[arrow shorten=0.33] $\ell$}] (v1) to (v3);
   \propag [sca, mom'={[arrow shorten=0.33] $\ell+k$}] (v3) to (v2);
   \vertex [dot] at (v1) {};
   \vertex [dot] at (v2) {};
   \node[kappavertex] at (v3) {$\kappa_\alpha$};
  \end{feynhand}
 \end{tikzpicture}}
 \qquad
 -\rmi\tilV^{\mathrm{tri2}}_{nn}(\bk) =
 \scalebox{0.95}{
 \begin{tikzpicture}[baseline=(o.base)]
  \begin{feynhand}
   \vertex (o) at (0,-0.1) {};
   \vertex (a) at (-2,1) {};
   \vertex (b) at (2,1) {};
   \vertex (c) at (-2,-1) {};
   \vertex (d) at (2,-1) {};
   \vertex (v1) at (-0.8,-1);
   \vertex (v2) at (0.8,-1);
   \vertex (v3) at (0,1);
   \vertex [font=\small] at (-2.1,1) {$k_1$}; 
   \vertex [font=\small] at (-2.1,-1) {$k_2$}; 
   \vertex [font=\small] at (2.4,1) {$k_1+k$}; 
   \vertex [font=\small] at (2.4,-1) {$k_2-k$}; 
   \vertex [font=\small] at (0.0,-1.4) {$\ell+k_2$}; 
   \node [font=\small] at (-0.8,-1.4) {$\sigma^{(2)}_i$};
   \node [font=\small] at (0.8,-1.4) {$\sigma^{(2)}_j$};
   \propag [with arrow=0.5] (c) to (v1);
   \propag [double, double distance=1.5pt, with arrow=0.5] (v1) to (v2);
   \propag [with arrow=0.5] (v2) to (d);
   \propag [with arrow=0.22, with arrow=0.78] (a) to (b);
   \propag [sca, mom'={[arrow shorten=0.33] $\ell$}] (v3) to (v1);
   \propag [sca, mom'={[arrow shorten=0.33] $\ell+k$}] (v2) to (v3);
   \vertex [dot] at (v1) {};
   \vertex [dot] at (v2) {};
   \node[kappavertex] at (v3) {$\kappa_\alpha$};
  \end{feynhand}
 \end{tikzpicture}}
\end{equation}
\caption{Triangle diagrams contributing to the $nn$ interactions in a pion superfluid.
    The external neutron energies are $k_{1,0}=k_{2,0}= - \delta/2$,
    and the energy transfer is static, or $k_0=0$.
    The filled box labeled $\kappa_\alpha$ denotes the seagull vertex, while the dots denote the axial-vector vertices.}
\label{fig:V-triangle}
\end{figure*}
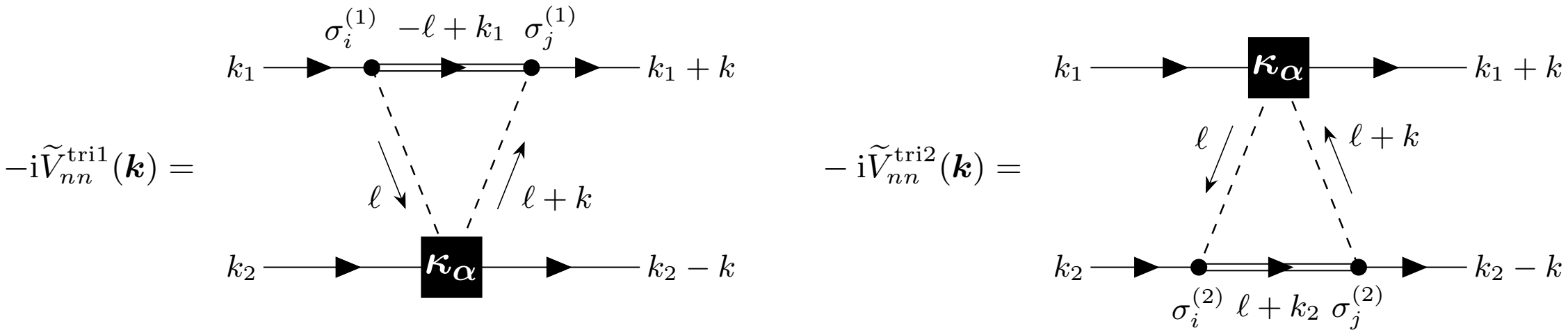

The two mirror contributions of triangle diagrams shown in Fig.~\ref{fig:V-triangle} read
\begin{subequations}
\begin{align}
\tilV_{nn}^{\mathrm{tri1}}(\bk)
&=
- \int\frac{\dd\ell_0}{2\pi\rmi}\frac{\dd^3 \bell}{(2\pi)^3}
\dfrac{\rmi}{(\ell_0)^2 - c_s^2\omega_1^2 + \rmi\epsilon}
\dfrac{\rmi}{(\ell_0)^2 - c_s^2\omega_2^2 + \rmi\epsilon}
\dfrac{\rmi}{-\ell_0 - \delta + \rmi\epsilon} N^{\mathrm{tri1}},
\\
\tilV_{nn}^{\mathrm{tri2}}(\bk)
&=
- \int\frac{\dd\ell_0}{2\pi\rmi}\frac{\dd^3 \bell}{(2\pi)^3}
\dfrac{\rmi}{(\ell_0)^2 - c_s^2\omega_1^2 + \rmi\epsilon}
\dfrac{\rmi}{(\ell_0)^2 - c_s^2\omega_2^2 + \rmi\epsilon}
\dfrac{\rmi}{\ell_0 - \delta + \rmi\epsilon} N^{\mathrm{tri2}},
\end{align}
\label{eq:V-triangle-def}
\end{subequations}
where the two expressions have the same vertex structure,
with the Pauli matrices acting on different nucleon lines:
\begin{subequations}
\begin{align}
    N^{\mathrm{tri1}}
    &=
    - 2\rmi c_s^4 g^2 \kappa_\alpha
    (\bsigma^{(1)}\cdot\bomega_2)\,
    (\bsigma^{(1)}\cdot\bomega_1)\,
    \left( (\ell_0)^2 + \bomega_1 \cdot \bomega_2 \right),
    \\
    N^{\mathrm{tri2}}
    &=
    - 2\rmi c_s^4 g^2 \kappa_\alpha
    (\bsigma^{(2)}\cdot\bomega_2)\,
    (\bsigma^{(2)}\cdot\bomega_1)\,
    \left( (\ell_0)^2 + \bomega_1 \cdot \bomega_2 \right).
\end{align}
\end{subequations}
In both cases, the phonon poles are at
$\ell_0 = \pm c_s \omega_{1} \mp \rmi\epsilon$ and
$\ell_0 = \pm c_s \omega_{2} \mp \rmi\epsilon$.
For $\delta>0$, the proton poles are at $\ell_0=-\delta+\rmi\epsilon$ and
$\ell_0=\delta-\rmi\epsilon$.
The phonon and proton poles do not obstruct the Wick rotation.
The phonon propagators and numerators are even in $\xi$, so the odd
part of each proton propagator vanishes:
\begin{equation}
 \mathrm{tri1}:~\frac{1}{-\rmi\xi-\delta}
 \to 
 -\frac{\delta}{\delta^2+\xi^2},
 \quad
 \mathrm{tri2}:~\frac{1}{\rmi\xi-\delta}
 \to
 -\frac{\delta}{\delta^2+\xi^2}.
 \label{eq:tri-proton-symmetrized}
\end{equation}
After the Fourier transformation, the coordinate-space potential is written as
\begin{subequations}
\begin{align}
 V^{\mathrm{tri1}}_{nn}(\br)
 &= - c_s^4g^2\kappa_\alpha \dfrac{2}{\pi} \int^\infty_0 \dd\xi \,
 \frac{\dd^3 \bomega_1}{(2\pi)^3} \frac{\dd^3 \bomega_2}{(2\pi)^3} \,
 \rme^{-\rmi \bomega_1\cdot\br} \rme^{\rmi \bomega_2\cdot\br} \,
 \frac{\delta}{\delta^2+\xi^2}\,
 \frac{(\bsigma^{(1)}\cdot\bomega_2)(\bsigma^{(1)}\cdot\bomega_1)\,
       (\bomega_1\cdot\bomega_2-\xi^2)}
      {\left(\xi^2+c_s^2\bomega_1^2\right)
       \left(\xi^2+c_s^2\bomega_2^2\right)},
 \\
 V^{\mathrm{tri2}}_{nn}(\br)
 &= - c_s^4g^2\kappa_\alpha \dfrac{2}{\pi} \int^\infty_0 \dd\xi \,
 \frac{\dd^3 \bomega_1}{(2\pi)^3} \frac{\dd^3 \bomega_2}{(2\pi)^3} \,
 \rme^{-\rmi \bomega_1\cdot\br} \rme^{\rmi \bomega_2\cdot\br} \,
 \frac{\delta}{\delta^2+\xi^2}\,
 \frac{(\bsigma^{(2)}\cdot\bomega_2)(\bsigma^{(2)}\cdot\bomega_1)\,
       (\bomega_1\cdot\bomega_2-\xi^2)}
      {\left(\xi^2+c_s^2\bomega_1^2\right)
       \left(\xi^2+c_s^2\bomega_2^2\right)}.
 \label{eq:tri-after-wick}
\end{align}
\end{subequations}

Using $\sigma^i\sigma^j=\delta^{ij}+\rmi\epsilon^{ijk}\sigma^k$, one can show
\begin{equation}
 (\bsigma\cdot\bomega_2)(\bsigma\cdot\bomega_1)
 =\bomega_1\cdot\bomega_2
 -\rmi\,\bsigma\cdot(\bomega_1\times\bomega_2).
\end{equation}
The spin-dependent term in the numerator vanishes after azimuthal integration as
\begin{align}
    (\bsigma\cdot\bomega_2)(\bsigma\cdot\bomega_1)
       (\bomega_1\cdot\bomega_2-\xi^2)
    \quad \to
    &\quad \bomega_1\cdot\bomega_2(\bomega_1\cdot\bomega_2 - \xi^2).
\end{align}
For both potentials, the polarizability tensors can be chosen as
\begin{align}
    \alpha^{(1)}_{\mu\nu}(\rmi\xi)
    =
    c_s^2 g^2 \dfrac{\delta}{\delta^2+\xi^2}
    \sum_{i=1}^{3}\delta_{\mu i}\delta_{\nu i},
    \quad
    \alpha^{(2)}_{\sigma\rho}(-\rmi\xi)
    &=
    c_s^2 \kappa_\alpha
    \left(\sum_{i=1}^{3}\delta_{\sigma i}\delta_{\rho i}
    - \delta_{\sigma 0} \delta_{\rho 0}\right).
    \label{eq:alpha-triangle}
\end{align}
The first tensor $\alpha^{(1)}$ contains the virtual proton and the two axial-vector couplings,
while $\alpha^{(2)}$ represents the seagull vertex.
The master form~\eqref{eq:V-master-form} gives the sum of the two mirror diagrams
in the coordinate space as
\begin{align}
 V^{\mathrm{tri}}_{nn}(\br)
 =
 V^{\mathrm{tri1}}_{nn}(\br) + V^{\mathrm{tri2}}_{nn}(\br)
 &=
 - 4 g^2\kappa_\alpha
 \int_{-\infty}^{\infty}\frac{\dd\xi}{2\pi}\,
 \frac{\delta}{\delta^2+\xi^2}
 \left[G_{ij}G_{ij}-c_s^2H_iH_i\right]
 \\
 &= -\frac{g^2 \kappa_\alpha c_s}{4\pi^3 \delta |\br|^7}
 \int_0^\infty\! \dd x\,\rme^{-2x}
 \frac{y^2}{x^2+y^2}
 \left[P_C(x)-c_s^2x^2(x+1)^2\right],
\end{align}
where we introduce $y=\delta |\br| /c_s$,
again use the replacement $x=\xi |\br|/c_s$,
and use Eq.~\eqref{eq:fbcontr}.

As a check of the long-range asymptotic behavior, for $y\gg1$,
\begin{align}
 V^{\mathrm{tri}}_{nn}(\br)
 \to
 -\frac{g^2 c_s \kappa_\alpha}{4\pi^3 \delta |\br|^7}
 \int_0^\infty\! \dd x\,\rme^{-2x}
 \left[P_C(x)-c_s^2x^2(x+1)^2\right]
 =-\frac{(43-7c_s^2) c_s g^2 \kappa_\alpha}
 {16\pi^3 \delta |\br|^7}.
\end{align}
This agrees with the mixed contribution
of the two-phonon exchange $nn$ potential within proton-less
superfluid EFT given in Eq.~\eqref{eq:Vnn-mixed-pless}.

\subsection{Football diagram}\label{sec:football}

\begin{figure}[b]
\centering
\begin{equation*}
 - \rmi \tilV^{\mathrm{fb}}_{nn} (\bk) = 
 \scalebox{0.9}{
  \begin{tikzpicture}[baseline=(o.base)]
   \begin{feynhand}
    \vertex (o) at (0,-0.1) {};   
    \vertex (a) at (2,1) {};
    \vertex (b) at (2,-1) {};
    \vertex (v1) at (0,1) {};
    \vertex (c) at (-2,1) {};
    \vertex (d) at (-2,-1) {};
    \vertex (v2) at (0,-1) {};
    \vertex at (-0.7,1.3) {$n$}; 
    \vertex at (-0.7,-1.3) {$n$}; 
    \vertex at (0.7,1.3) {$n$}; 
    \vertex at (0.7,-1.3) {$n$}; 
    \propag [with arrow=0.22, with arrow =0.78] (c) to (a);
    \propag [with arrow=0.22, with arrow =0.78] (d) to (b);
    \propag [sca, mom'={[arrow shorten=0.3] $\ell$}] (v1) to [out=180,in=180, looseness=1] (v2);
    \propag [sca, revmom={[arrow shorten=0.3] $\ell + k$}] (v1) to [out=0,in=0, looseness=1] (v2);
    \node[seagullvertex] at (v1) {}; 
    \node[seagullvertex] at (v2) {}; 
  \end{feynhand}
 \end{tikzpicture}}
\end{equation*}
 \caption{
 Football diagram of the two-phonon exchange contribution to the $nn$ potential.
 The solid and dashed lines denote neutrons and phonons, respectively.
 The gray-filled circles denote the generic local seagull vertices defined in Eq.~\eqref{eq:Lseagull-general}.
 }
 \label{fig:nn-football}
\end{figure}
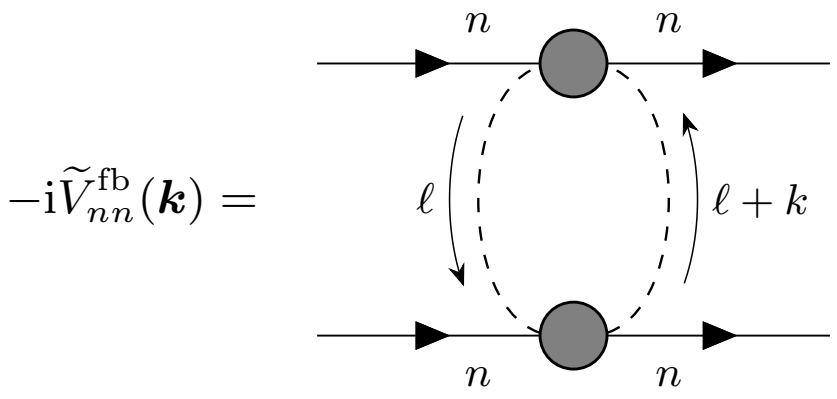

Let us consider the two-phonon exchange potential generated by local seagull vertices arising from the interaction Lagrangian
\begin{equation}
 \Lcal_{nn\varphi\varphi}
 =n^\dagger n
 \left[
  h_t (\partial_0\varphi)^2
  + h_x (\bnab\varphi)^2
 \right].
 \label{eq:Lseagull-general}
\end{equation}
The couplings may satisfy $h_t \ne h_x$ when one employs
the proton-less Lagrangian~\eqref{eq:protonless_lagrangian}.
With the momentum assignment in Fig.~\ref{fig:nn-football},
the potential contribution is given by
\begin{align}
    \tilV^{\mathrm{fb}}_{nn}(\bk)
    =
    - 2 \int \dfrac{\dd\ell_0}{2\pi\rmi} \dfrac{\dd^3 \bell}{(2\pi)^3}
    \dfrac{
     \left[ -h_t (\ell_0)^2 - h_x \bomega_1\cdot \bomega_2 \right]^2
    }{
     \left( (\ell_0)^2 - c_s^2(\bomega_1)^2 + \rmi\epsilon \right)
     \left( (\ell_0)^2 - c_s^2(\bomega_2)^2 + \rmi\epsilon \right)
    }.
\end{align}
Wick rotation $\ell_0 \to \rmi\xi$ gives
\begin{align}
    \tilV^{\mathrm{fb}}_{nn}(\bk)
    =
    - 2 \int \dfrac{\dd\xi}{2\pi} \dfrac{\dd^3 \bell}{(2\pi)^3}
    \dfrac{
     \left[ h_t \xi^2 - h_x \bomega_1\cdot \bomega_2 \right]^2
    }{
     \left( \xi^2 + c_s^2(\bomega_1)^2 \right)
     \left( \xi^2 + c_s^2(\bomega_2)^2 \right)
    }.
\end{align}
The polarizability tensor in this case is constant:
\begin{align}
  \alpha_{\mu\nu}
  :=
  -h_t \delta_{\mu 0} \delta_{\nu 0}
  +h_x \sum^3_{i=1}
  \delta_{\mu i} \delta_{\nu i}.
  \label{eq:alpha-football}
\end{align}
After Fourier transformation to the coordinate space,
the potential takes the master form~\eqref{eq:V-master-form}:
\begin{align}
  V^{\text{fb}}_{nn}(\br)
  &= -\frac{1}{\pi}\int_{-\infty}^{\infty}\!\dd\xi\;
     \alpha^{(1)}_{\mu\nu}\alpha^{(2)}_{\rho\sigma}\,
     \Gcal_{\mu\rho}(\rmi \xi,-\br)\,
     \Gcal_{\nu\sigma}(\rmi \xi,\br)
  \nonumber\\
  &= -\frac{2}{\pi}\int_{0}^{\infty} \dd\xi
     \left[
       h_t^2\,S^2
       - \frac{2h_t h_x}{c_s^2}\,H_i H_i
       + \frac{h_x^2}{c_s^4}\,G_{ij}G_{ij}
     \right],
  \label{eq:V-football-master}
\end{align}
where indices in the second line run $i,j=1,2,3$.

All three contractions in Eq.~\eqref{eq:V-football-master}
share the same exponential and differ only by a polynomial,
\begin{align}
  S^2 = \frac{\rme^{-2x}}{16\pi^2 r^6}\,x^4 ,\quad
  H_iH_i = \frac{\rme^{-2x}}{16\pi^2 r^6}\,x^2(x+1)^2 ,\quad
  G_{ij}G_{ij} = \frac{\rme^{-2x}}{16\pi^2 r^6}\,P_C(x),
  \label{eq:fbcontr}
\end{align}
with $x=\xi r/c_s$ and $P_C(x) = x^4+4x^3+10x^2+12x+6$.
The integrals can be performed analytically. The required integrals are
\begin{align}
  \int_0^\infty \dd x\,\rme^{-2x} x^4 = \frac{3}{4},\quad
  \int_0^\infty \dd x\,\rme^{-2x} x^2(x+1)^2 = \frac{7}{4},\quad
  \int_0^\infty \dd x\,\rme^{-2x} P_C(x) = \frac{43}{4}.
  \label{eq:fbmoments}
\end{align}
The football contribution therefore has a van der Waals-type tail,
\begin{align}
  V^{\mathrm{fb}}_{nn}(\br)
  = -\frac{3c_s^4h_t^2 - 14c_s^2h_th_x + 43h_x^2}{32\pi^3c_s^3|\br|^7}.
  \label{eq:V-football-result}
\end{align}
This potential is always attractive since the numerator
is positive definite regardless of the values of $h_t$ and $h_x$.
Setting $h_t=0$ reproduces the result of Ref.~\cite{Fujii:2022bua}.

\end{document}